\documentclass[11pt]{article}
\usepackage[T1]{fontenc}
\usepackage[utf8]{inputenc}
\usepackage{lmodern,microtype}
\usepackage[margin=1in]{geometry}
\usepackage{amsmath,amssymb,amsthm,mathtools,booktabs}
\usepackage{tikz}
\usepackage{array}
\usetikzlibrary{arrows.meta}
\definecolor{linkink}{HTML}{055E61}
\definecolor{accent}{HTML}{84421D}
\definecolor{faint}{HTML}{EAF3F3}
\usepackage[colorlinks=true,linkcolor=linkink,citecolor=linkink,urlcolor=linkink,
            bookmarksnumbered=true,bookmarksopen=true,bookmarksopenlevel=1]{hyperref}
\hypersetup{pdftitle={Tight Bounds for Online Load Balancing in Random Order and under Unknown i.i.d. Arrivals},
 pdfauthor={Ohad Ayvazo and Ilan Reuven Cohen},
 pdfsubject={Hidden graphs, two choices, and the dependence on the offline makespan}}
\newtheorem{theorem}{Theorem}
\newtheorem{lemma}{Lemma}
\newtheorem{corollary}{Corollary}
\newenvironment{informal}[1]{%
  \par\addvspace{\medskipamount}\noindent
  \phantomsection\label{inf:#1}%
  \textbf{\hyperref[thm:#1]{Theorem~\ref*{thm:#1}} (informal).}\enspace
  \ignorespaces
}{\par\addvspace{\medskipamount}}
\newcommand{\overview}[1]{\hyperref[inf:#1]{informal statement of Theorem~\ref*{thm:#1}}}
\newcommand{\E}{\mathbb E}
\newcommand{\Prb}{\mathbb P}
\newcommand{\OPT}{\operatorname{OPT}}
\newcommand{\OF}{\OPT_{\mathrm{frac}}}
\newcommand{\one}{\mathbf 1}
\newcommand{\cD}{\mathcal D}

\allowdisplaybreaks[1]
\title{Tight Bounds for Online Load Balancing\\
       in Random Order and under Unknown i.i.d.\ Arrivals}
\author{%
  \begin{tabular}{@{}c@{\hspace{2.5em}}c@{}}
    Ohad Ayvazo & Ilan Reuven Cohen\\[1pt]
    \small\href{mailto:ohadayvazo7@gmail.com}{\texttt{ohadayvazo7@gmail.com}} &
    \small\href{mailto:ilan-reuven.cohen@biu.ac.il}{\texttt{ilan-reuven.cohen@biu.ac.il}}\\[4pt]
    \multicolumn{2}{c}{\normalsize Faculty of Engineering, Bar-Ilan University, Israel}
  \end{tabular}%
}
\date{}

\begin{document}
\maketitle
\vspace{-2.6em}
\begin{abstract}
A unit job names two machines, and an online scheduler must choose one
immediately. Suppose the jobs are independent uniform draws from the edges
of a fixed graph on $d$ machines. We show that hiding the graph raises the
optimal worst-case competitive ratio from $\Theta(\log\log d)$ to
$\Theta(\sqrt{\log d})$, answering a question of Bansal, Prabhu, Singla,
and Sundaram. Even with exactly $d$ jobs, every randomized scheduler
faces a connected simple graph on which, with high probability, its
load is $\Omega(\sqrt{\log d})$ while the offline optimum is two.
The lower bound holds even if the scheduler knows the realized
optimum in advance.

We next ask how the optimal competitive ratio depends on the offline load.
Our new matching upper and lower bounds show that for unrelated machines
with arbitrary eligible sets and processing times at most one, the optimal
worst-case expected makespan is
\[
  \Theta\!\left(b+\sqrt{b\log d}\right)
\]
for every real $b\ge1$. Here $b$ is the offline optimum in random order
or its expectation under unknown i.i.d.\ arrivals. Our bound improves
on earlier guarantees for intermediate loads and is tight even when
each job has just two choices. In this setting, a simple greedy
algorithm with two counters per machine attains the bound for unit jobs.
\end{abstract}

\section{Introduction}\label{sec:intro}

An arriving job can run on either of two machines. One will be needed
by many future jobs, while the other will rarely appear again. How can
the scheduler tell which machine to save?

Bansal, Prabhu, Singla, and Sundaram~\cite{BPSS26} gave an
$O(\log\log d)$ competitive algorithm for uniform sampling from a known
graph and asked whether this guarantee survives when the graph is hidden.
We answer in the negative, independently of concurrent work by
Yuanhongde Wang~\cite{Wang26}. We also resolve the case of
\textbf{exactly $d$ jobs on $d$ machines}, which Wang leaves open.
For every randomized scheduler, we construct a connected simple graph
on which, with high probability, the scheduler incurs load
$\Omega(\sqrt{\log d})$ while the offline optimum is two.
Even knowing the realized optimum in advance does not help.

How does the cost of uncertainty change as the offline load grows?
In random order, the $O(\sqrt{\log d})$ competitive ratio of Cheng,
Feldman, Peng, and Tang~\cite{CFPT26} gives expected makespan
$O(b\sqrt{\log d})$ for offline optimum $b$.
For unrelated machines with arbitrary eligible sets and processing
times at most one, we show that for every $b\ge1$ the optimal
competitive ratio is of order $1+\sqrt{(\log d)/b}$. This improves
earlier guarantees throughout $1\ll b\ll\log d$ and becomes constant
at $b=\log d$. The matching lower bounds hold even with two choices per job.

\subsection{The two arrival models}\label{sec:models}

There are $d$ machines and $T$ jobs. Each job reveals the machines
on which it can run and the time it takes on each. The scheduler
must assign it immediately. The goal is to minimize the
\emph{makespan}, the largest total processing time on any machine.
The offline optimum is the smallest makespan achievable with all jobs
known in advance.

In \emph{random order}, an adversary fixes a multiset of jobs, possibly
with repetitions, and the jobs arrive in a uniformly random order.
Here $b$ is the offline optimum of that multiset. Under \emph{i.i.d.\
arrivals}, the jobs are independent samples from one distribution.
Here $b$ is the expected offline optimum. We call the distribution
\emph{unknown} when the scheduler receives no description of it.
In either model the competitive ratio compares the expected online
makespan with $b$.

Section~\ref{sec:techniques} explains the main ideas, Section~\ref{sec:model}
gives the formal definitions, and Section~\ref{sec:consequences}
connects the two arrival models.

\begin{center}
\small
\begin{tabular*}{\linewidth}{@{}l@{\extracolsep{\fill}}lll@{}}
\toprule
Result & Setting & Main idea & Formal statement and proof\\
\midrule
\hyperref[inf:equal]{Theorem~\ref*{thm:equal}} & Hidden graph, $T=d$ & Swaps and cliques & Section~\ref{sec:unit-hidden}\\
\hyperref[inf:unit]{Theorem~\ref*{thm:unit}} & Unit edges, random order & Greedy on two copies & Section~\ref{sec:unit}\\
\midrule
\hyperref[inf:iid]{Theorem~\ref*{thm:iid}} & General offline load & Counting exchanges & Appendix~\ref{sec:lower-general}, Corollary~\ref{cor:ro}\\
\hyperref[inf:general]{Theorem~\ref*{thm:general}} & Unrelated machines & Learning two scales & Appendix~\ref{sec:general}, Corollary~\ref{cor:iid}\\
\bottomrule
\end{tabular*}
\end{center}

\subsection{Tight bounds for unit edges}\label{sec:unit-results}

A \emph{unit edge} represents a job that takes one unit of time on either
of two machines. We draw edges independently and uniformly from a
fixed graph. The scheduler sees the endpoints of each arriving edge
but has no description of the graph.

\begin{informal}{equal}
For every randomized online algorithm, there is a connected simple
graph on $d$ machines such that, after exactly $d$ draws, the algorithm
has makespan $\Omega(\sqrt{\log d})$ and the offline optimum is two
with high probability.
The expected offline optimum is $2+o(1)$. These guarantees hold even
if the algorithm knows the number of edges in the graph and the
realized offline optimum before the first arrival.
\end{informal}

The offline optimum of two is best possible, since with high probability
at least one machine never appears among the $d$ independent draws.

For the upper bound, an adversary chooses the multiset of edges.
Only their order is random.

\begin{informal}{unit}
A deterministic greedy algorithm with two counters per machine achieves
expected makespan $O(b+\sqrt{b\log d})$ for unit edges in random order.
It needs to know only the number of machines.
\end{informal}

Under independent sampling, the order is uniform given the multiset.
The same bound holds with $b$ equal to the expected offline optimum.
Thus the optimal worst-case ratio for hidden graphs is
$\Theta(\sqrt{\log d})$ even when restricted to $T=d$.

\newpage
\subsection{Tight bounds for general offline load}\label{sec:general-results}

The lower bound in \hyperref[inf:equal]{Theorem~\ref*{thm:equal}}
matches the upper bound in \hyperref[inf:unit]{Theorem~\ref*{thm:unit}}
at an expected offline load of $2+o(1)$. Every schedule has expected
makespan at least $b$. Does the $\sqrt{b\log d}$ term remain necessary
as $b$ grows toward $\log d$?

\begin{informal}{iid}
Even for unit jobs with two choices, every randomized online algorithm
has expected makespan $\Omega(b+\sqrt{b\log d})$ on some instance.
This holds for every integer $b\ge1$ in random order and every real
$b\ge2$ under unknown i.i.d.\ arrivals.
\end{informal}

Appendix~\ref{sec:lower-general} constructs two distributions. One sets
the mean optimum to $b$. The other makes the realized optimum equal
to $b$ with high probability while forcing a large online load.
The second guarantee lets us select a fixed hard multiset for random
order (Corollary~\ref{cor:ro}).

We next ask whether the upper bound for unit edges extends to unrelated
machines. A job may now have many eligible machines, and assigning it
to a less loaded one can increase its processing time by an arbitrary factor.

\begin{informal}{general}
If every eligible processing time is at most one, a deterministic
online algorithm for unrelated machines achieves expected makespan
$O(b+\sqrt{b\log d})$ in both random order and the unknown i.i.d.\ model.
\end{informal}

Appendix~\ref{sec:general} gives a stronger bound that adapts to the
largest eligible processing time. Corollary~\ref{cor:iid} derives the
i.i.d.\ guarantee. By scaling the two-choice lower bounds,
Corollary~\ref{cor:cap} gives the sharp competitive ratio for unrelated
machines with processing times at most one. For every real $b\ge1$
in either model, the ratio is
\[
 \Theta\!\left(1+\sqrt{\frac{\log d}{b}}\right).
\]
At $b=\sqrt{\log d}$, for example, this sharpens the earlier
$O(\sqrt{\log d})$ guarantee to an optimal competitive ratio of
$\Theta((\log d)^{1/4})$.

\subsection{Related work}\label{sec:related}

\paragraph{Adversarial arrivals and the offline benchmark.}
Even when all jobs have unit size, an adversary can gradually
narrow the set of eligible machines. Azar, Naor, and
Rom~\cite{ANR95} proved an $\Omega(\log d)$ lower bound on the
competitive ratio in this setting, even for randomized algorithms. Aspnes et al.~\cite{AAFPW97} gave a matching
$O(\log d)$ upper bound for unrelated machines using an exponential
penalty for high loads.

With all jobs available in advance, Lenstra, Shmoys, and
Tardos~\cite{LST90} obtained a factor-two approximation for unrelated
machines by rounding a fractional schedule. The rounding of Shmoys
and Tardos~\cite{ST93} groups fractions of jobs into slots on each
machine. We use this idea in Appendix~\ref{sec:general}. The schedule
of a prefix tells us which machine to try for the current job. We can
recompute this schedule at every arrival, but the assignments we have
already made are irrevocable.

\newpage
\paragraph{Random order.}
Im, Kumar, Li, Petety, and Purohit~\cite{IKLPP24} gave an
$O(\log d/\log\log d)$ competitive ratio for unrelated machines and an
$\Omega(\sqrt{\log d})$ lower bound on trees. Their lower bound already
holds when the offline optimum is one. Cheng, Feldman, Peng, and
Tang~\cite{CFPT26} achieved the matching worst-case ratio
$O(\sqrt{\log d})$ in expectation and with high probability, with a
near-linear running time. Wenqian Wang, Xu, and Zhang~\cite{WXZ26}
also obtained the matching expected ratio.

A useful property of random order is that, given the multiset of the
first $t$ jobs, each occurrence is equally likely to be the current
one. Kesselheim et al.~\cite{KRTV18} use this principle in online
packing, solving a scaled linear program on each prefix and rounding
the decision for the arriving request. In scheduling, Wang, Xu, and
Zhang~\cite{WXZ26} obtain recommendations from offline schedules of
successive prefixes. Cheng et al.~\cite{CFPT26} use machine prices to
construct a primary choice and a short list of alternatives.
Our algorithm for unrelated machines builds on this pricing method.
For unit edges, a minimum-degree ordering of the prefix suffices.
We count how often a machine receives a proposal, including those
proposals that the algorithm rejects.

\paragraph{The power of two choices.}
In the classical model of Azar et al.~\cite{ABKU99}, each job chooses
two machines independently and uniformly. With $d$ unit jobs on $d$
machines, assigning each job to a less loaded choice gives a maximum
load of order $\log\log d$ with high probability. Kenthapadi and
Panigrahy~\cite{KP06} studied how this load changes when the two
choices must form an edge of a regular or almost regular graph.
For regular graphs, Bansal and Feldheim~\cite{BF24} bound the gap
between the largest and smallest loads in terms of the degree and
edge connectivity, for arbitrary horizons.

With more than two choices, the eligible sets form a hypergraph.
For $d$ unit jobs on $d$ machines, Godfrey~\cite{Godfrey08} showed
that greedy with random tie breaking achieves constant maximum load
with high probability when the sets are sufficiently large and
balanced. Under an additional restriction on how often pairs occur
together, Greenhill, Mans, and Pourmiri~\cite{GMP23} showed that
inspecting just two random members of each set suffices for
$O(\log\log d)$ maximum load over a linear number of arrivals.
Our distributions can concentrate on a small set of machines. In
that case even an offline scheduler may incur a large load, which is
why we measure performance relative to the optimum of the sampled jobs.

\paragraph{Known and hidden graphs.}
Bansal et al.~\cite{BPSS26} obtained the optimal $O(\log\log d)$
competitive ratio for independent uniform draws from any known graph.
They decompose the graph into bipartite pieces with controlled degree
imbalance and use thresholds to limit interactions between pieces.
They also show that greedy with random tie breaking can perform poorly
even on mildly irregular graphs. Their question about hidden graphs
asks whether \emph{any} algorithm can attain the same guarantee without
access to the graph.

\paragraph{Concurrent research.}
Yuanhongde Wang~\cite{Wang26} independently proves an $\Omega(\sqrt{\log d})$
lower bound on the worst-case competitive ratio for uniform sampling
from a hidden graph. Wang leaves open the case of exactly as many
jobs as machines. Theorem~\ref{thm:equal} resolves this case with
offline optimum two and online load $\Omega(\sqrt{\log d})$ with
high probability. Both proofs exploit interchangeable endpoints.
Wang bounds the expected load of one root. We exchange many disjoint
pairs simultaneously to force a large load with high probability,
then use cliques to reach $T=d$ while keeping the offline load small.
For larger offline loads, we must hide the same root across several jobs.
As successive jobs reveal the hidden roles
of their endpoints, we bound the likelihood of entire batches under
alternative labelings.

\newpage
\paragraph{Dependence on the offline load.}
The recent $O(\sqrt{\log d})$ upper bounds for random order~\cite{CFPT26,WXZ26}
and Wang's $\Omega(\sqrt{\log d})$ lower bound~\cite{Wang26} leave open how
the optimal competitive ratio depends on the offline load $b$.
The random-order ratio gives an expected makespan of $O(b\sqrt{\log d})$.
For processing times at most one, Gupta and Molinaro~\cite{GM16} and
Molinaro~\cite{Mol17} give a random-order bound of
$(1+\varepsilon)b+O((\log d)/\varepsilon)$ for $0<\varepsilon\le1$.
When $b\ge\log d$, choosing $\varepsilon=\sqrt{(\log d)/b}$ yields
$b+O(\sqrt{b\log d})$, with leading constant one.

Under the same bound on processing times, \textbf{our matching upper and
lower bounds establish the optimal worst-case expected makespan
$\boldsymbol{\Theta(b+\sqrt{b\log d})}$} in both models for every $b\ge1$.
This improves on both earlier guarantees throughout $1\ll b\ll\log d$.
For example, at $b=\sqrt{\log d}$, both give $O(\log d)$, whereas the
optimal expected makespan is $\Theta((\log d)^{3/4})$.
The matching lower bounds hold even with two choices per job.

\paragraph{Known distributions on unrelated machines.}
In concurrent work, Cheng, Jia, and Peng~\cite{CJP26} give a
deterministic $O(\log\log d)$-competitive algorithm when the horizon
and a finite distribution over processing-time vectors are given.
Their algorithm uses the distribution to prepare ordered lists of
backup machines and allows arbitrary eligible sets.

The cost of hiding the distribution is already visible for unit jobs
with two choices. For uniform sampling from a graph, the optimal
worst-case ratio is $\Theta(\log\log d)$ when the graph is
known~\cite{ABKU99,BPSS26}. When it is hidden, the ratio rises to
$\Theta(\sqrt{\log d})$ by Theorems~\ref{thm:equal}
and~\ref{thm:unit}. This gap persists for $T=d$ even if the scheduler
knows the realized offline optimum in advance.

\paragraph{Advance samples and predictions.}
A scheduler can also receive information about the input before
the first decision. Argue et al.~\cite{AFGS22} study restricted
assignment when the scheduler sees a random sample and schedules the
remaining jobs. Gupta and Molinaro~\cite{GM26} give guarantees for
unrelated machines when the scheduler sees a sample and then schedules
the entire instance in arbitrary order. For this second model,
suppose that all processing times are at most one and the sample
contains a fixed positive fraction of the jobs. For any fixed
$\varepsilon>0$, Faw, Singla, and Wang~\cite{FSW26} achieve a
$(1+\varepsilon)$ approximation with high probability once the
offline optimum exceeds a sufficiently large multiple of $\log d$.

For independent arrivals, a training instance consists of one fresh
draw from each job's distribution. Under a small-items assumption,
Cohen and Panigrahi~\cite{CP25} use
$O((d/\log d)\log(d/\varepsilon))$ independent training instances
to learn a single $d$-dimensional weight vector that guides near-optimal
online allocation. For generalized load balancing, Faw et al.~\cite{FSW26}
use just one training instance to achieve makespan at most
$(1+\varepsilon)$ times the expected offline optimum with high probability
when this optimum is sufficiently large. Under i.i.d.\ arrivals, one
training instance still amounts to $T$ advance samples.

Lattanzi et al.~\cite{LLMV20} use predicted machine weights for
restricted assignment. Li and Xian~\cite{LX21} extend this approach
to unrelated machines by also predicting dual prices. Our random-order
and unknown i.i.d.\ algorithms receive neither predictions nor advance
samples. Every job used to learn about demand must itself be scheduled
immediately.

\clearpage
\section{Our techniques}\label{sec:techniques}

What can the scheduler learn from the jobs seen so far? Our lower
bounds construct different explanations of the same history that
call for different decisions. Our upper bounds use the history to
propose a machine for each job and limit the cost of poor proposals.

For unit edges, both bounds reflect the same \emph{tradeoff between
depth and load}. The upper bound traces a large counter along a path
of $2h$ machines, losing at most $3b$ per step. Counting proposals
on this path then gives an expected makespan of $O(bh+(\log d)/h)$. The lower bound
aims to force $\Theta(b)$ assignments to the same machine in each of
$h$ layers. To hide its identity, we expand the graph by a factor of
$2^{\Theta(bh)}$ per layer, or $2^{\Theta(bh^2)}$ overall. For
$1\le b\le\log d$, minimizing the upper bound and maximizing the
depth that fits on $d$ machines both give $bh^2\asymp\log d$, hence
$bh\asymp\sqrt{b\log d}$.

\subsection{Hiding the root under independent sampling}

How can $d$ independent draws force a large online load while the
offline optimum stays at two? We separate the two tasks. A small
\emph{core} of machines forces the online load. Disjoint cliques on
the other machines absorb the remaining jobs. We first study the
core on its own, with far fewer jobs than machines.

\paragraph{Why a tree fails.}
In the randomly labeled tree of Im et al.~\cite{IKLPP24}, the
scheduler cannot always tell which endpoint is the parent. Can we
use such a tree for the core? Three copies of an edge force load at
least two, so
keeping the expected optimum at $1+o(1)$ on a tree with $n$ edges
requires $o(n^{2/3})$ draws. With so few draws, long paths rarely
survive and greedy has constant expected load
(Section~\ref{sec:tree-obstruction}).

\paragraph{Shared children.}
Start with many roots. At each new layer, every earlier vertex
chooses a random subset of that layer as its children. Two parents
can thus share a child. We randomly permute the machine labels and
sample edges uniformly with replacement. The scheduler sees only
the two labels of each job. It sees neither the layers nor which
endpoint is the parent.

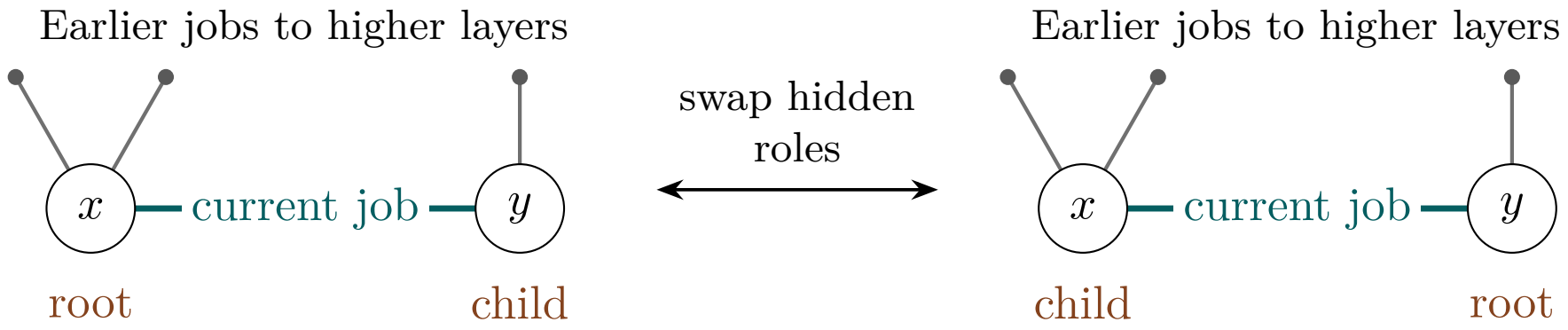
\begin{figure}[htbp]
\centering
\begin{tikzpicture}[x=1cm,y=1cm,font=\small,
vertex/.style={circle,draw,fill=white,minimum size=6.6mm,inner sep=0pt},
past/.style={line width=.8pt,draw=black!56}]
\foreach \i/\t/\u in {0/root/child,7.4/child/root}{
  \begin{scope}[shift={(\i,0)}]
  \draw[past] (.22,1.92)--(.78,.94)--(1.34,1.92);
  \draw[past] (3.98,1.92)--(3.98,.94);
  \foreach \x in {.22,1.34,3.98}{\fill[black!65] (\x,1.92) circle (1.7pt);}
  \node[font=\footnotesize] at (2.37,2.28){Earlier jobs to higher layers};
  \draw[linkink,line width=1.3pt] (.78,.94)--(3.98,.94);
  \node[fill=white,inner sep=2pt,text=linkink] at (2.38,.94){current job};
  \node[vertex] at (.78,.94){$x$};
  \node[vertex] at (3.98,.94){$y$};
  \node[text=accent] at (.78,.24){\t};
  \node[text=accent] at (3.98,.24){\u};
  \end{scope}
}
\draw[{Stealth[length=2mm]}-{Stealth[length=2mm]},line width=.7pt] (5,1.08)--(7.1,1.08);
\node[align=center,font=\footnotesize] at (6.05,1.59){swap hidden\\roles};
\end{tikzpicture}
\caption{Two equally likely explanations of one public history. The labels
and previously observed jobs agree, but the endpoint that is a root changes.
The earlier neighbors need not form isomorphic subtrees.}
\label{fig:swap}
\end{figure}

Consider the first $T_0$ draws from the core. We choose $T_0$ and the
neighborhood sizes so that each root expects $2^i$ jobs to layer $i$.
Fix a root. With constant probability, its first job to any of the
first $j$ layers goes to layer $j$ itself. Suppose no other parent
sends a sampled job to the chosen child. Then every earlier job touching either endpoint
went to a layer beyond $j$, where both endpoints choose children
by identical rules. We can swap their labels and their roles in
those higher layers without changing anything the scheduler has seen
(Figure~\ref{fig:swap}).

For each layer we find many disjoint pairs of this kind. We can
independently swap each pair with probability $1/2$ while preserving
the distribution of the experiment. Whatever label the scheduler
chooses, the current coin makes it the root with probability $1/2$.
Fix a layer and reveal its coins in arrival order. With high probability,
a constant fraction of the roots receive a job in that layer.
A~union bound covers all layers, though the roots may differ across
layers. Summing over $\Theta(\sqrt{\log d})$ layers and averaging
over all roots shows that some root receives $\Omega(\sqrt{\log d})$ jobs.

\begin{figure}[htbp]
\centering
\begin{tikzpicture}[x=1cm,y=1cm,
  v/.style={circle,draw,fill=white,inner sep=0pt,minimum size=5.6mm},
  arr/.style={-{Stealth[length=2mm]},line width=.75pt}]
\foreach \x in {0,7.45}{
 \begin{scope}[shift={(\x,0)}]
  \node[v] (a) at (0,.7){};
  \node[v] (b) at (1.5,.7){};
  \node[v] (c) at (3,.7){};
  \node[v] (d) at (4.5,.7){};
  \draw[arr,linkink] (a) to[bend left=35] (b);
  \draw[arr,linkink] (b) to[bend left=35] (a);
  \ifdim\x pt=0pt
   \draw[arr] (b)--(c); \draw[arr] (c)--(d);
   \node[font=\small] at (2.25,-.20){One doubled edge};
  \else
   \draw[arr,linkink] (c) to[bend left=35] (d);
   \draw[arr,linkink] (d) to[bend left=35] (c);
   \draw[accent,dashed,line width=1.1pt] (b)--(c);
   \node[font=\small] at (2.25,-.20){Two doubled edges};
  \fi
 \end{scope}
}
\end{tikzpicture}
\caption{An arrow points to the assigned endpoint. On the right the two
pairs of copies use up all four endpoints, leaving no room for the dashed
job. The path count controls precisely this kind of obstruction.}
\label{fig:doubled}
\end{figure}
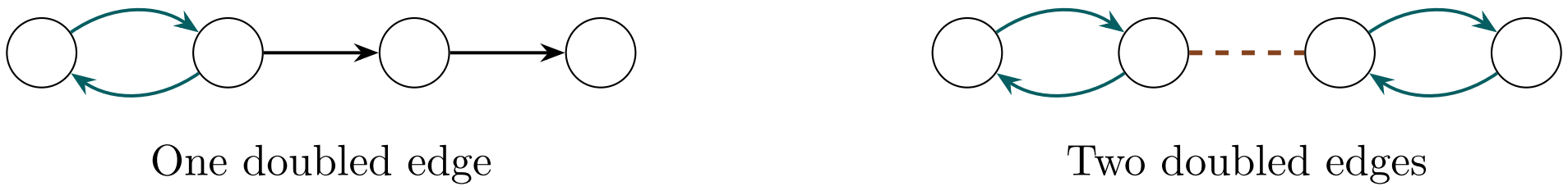

\paragraph{Why the sampled jobs fit.}
Even a repeated edge can be harmless. In a tree with one doubled
edge, assign its copies to opposite endpoints and direct all other
edges outwards from them (Figure~\ref{fig:doubled}). We obtain a
forest with at most one doubled edge per tree by deleting $o(1)$
jobs in expectation. Each restored job adds at most one to the load.

\paragraph{Reaching exactly $d$ jobs.}
We join each clique to the core by a single edge and choose the clique
sizes so that, with high probability, between $T_0$ and $3T_0$ of the
$d$ draws land in the core and none hits a joining edge. The first
$T_0$ core jobs force the online load, while even $3T_0$ core jobs fit
at load one with high probability. The cliques receive more jobs than
they have machines but can accommodate them at load two. They determine
the offline optimum without revealing the hidden roots.

\subsection{From a single hidden endpoint to a batch of jobs}

For $1\le b\le\log d$, we seek $r=\Theta(b)$ assignments to the
same root in each of $h=\Theta(\sqrt{(\log d)/b})$ layers. This
would give load $w=rh=\Theta(\sqrt{b\log d})$. But the first few
jobs in a batch may give away the root. How much can the scheduler
learn from them?

\paragraph{Many possible explanations.}
Machines play two roles, \emph{centers} and \emph{hubs}. The first
centers are the roots. Each layer adds new centers and a pool of
hubs. A job joins a center to a hub drawn uniformly from the pool or
a hidden subset. New centers produce jobs to their own pool much less
often than roots do. In later layers their rates agree.

Give the pools time windows in reverse layer order. A root succeeds
if, for every pool, it sends no jobs there before its window and
exactly $r$ during it. Many roots succeed with high probability.
At the end of window $j$, a successful root has sent no jobs to lower
layers, so only jobs to pool $j$ distinguish it from a new center.

\paragraph{Counting diversions.}
To keep every load below $w$, the scheduler must divert a job from
each successful root to a hub. Some layer $j$ sees many diversions.
By the end of its window, mark each center with a job among the first
$w-1$ assignments to a hub. At low load every diversion marks its
center, yet $m_j$ hubs can mark at most $wm_j$ centers.

Swap a marked root's label with that of any new center, keeping the
observations through this window fixed. The new center inherits the
mark. The swap costs at most a factor $2^{32w}$ in probability, yet
at most $wm_j$ of the $2^{42w}m_j$ new centers can be marked. This
small fraction offsets the cost (Appendix~\ref{sec:exchanges}).

\paragraph{Setting the optimum.}
For unknown i.i.d.\ arrivals we vary the probability of one pair
to set the expected optimum to $b\ge2$. For random order we sample
uniformly from a graph, adding a clique for integer $b\ge2$.
With high probability the optimum is exactly $b$ and the online
load is large. Conditioning on the multiset gives the random-order
bound (Section~\ref{sec:consequences}).

\enlargethispage{.65\baselineskip}
\newpage
\subsection{Greedy on two copies and a path of distinct machines}

For unit edges in random order, Cheng et al.~\cite{CFPT26}
take recommendations from an optimal prefix schedule after a greedy
warm-up, enforce a quota and trace rejected jobs along a directed
trail. A trail can revisit machines. We want a large load to force
large loads on many \emph{distinct} machines. We achieve this by
using one orientation to make proposals and another to trace the
decisions backwards.

\paragraph{Choosing an endpoint.}
On the graph of jobs seen so far, including the new edge, repeatedly
remove a vertex of minimum degree, breaking ties by label. Orient
each edge from the endpoint removed earlier to the one removed
later~\cite{BKPPS17}. For the new edge $p\to q$,
propose $p$ and call $q$ the alternative.

Each machine $v$ has two counters. The counter $A_v$ counts jobs
assigned to $v$ as the proposed endpoint, and $Z_v$ counts jobs
assigned there as the alternative. We increment the smaller of
$A_p$ and $Z_q$ and assign the job to its machine, favoring $p$
on ties. A rejected proposal leaves $A_p$ unchanged. The actual
load on $v$ is $A_v+Z_v$.

\paragraph{Tracing a large counter.}
Apply the same removal rule to the final graph, which only the
analysis sees. Every subgraph has average degree at most $2b$,
since an offline schedule can fit at most $b$ edges per vertex.
Thus in the final graph and in every prefix, each vertex has at
most $2b$ outgoing edges. All these orientations are acyclic.

Among the last $3b$ increments of a large counter, at least one
came from an edge pointing into its machine in the final orientation.
Follow that edge backwards. The competing counter was at least as
large at the time of comparison, so its final value is at most $3b$
below the one we started from. It also has the opposite type,
whichever way the edge pointed at arrival.

This is where the two counters help. Following the final orientation
backwards prevents revisits, and the greedy comparisons alternate
between $A$ and $Z$. For any integer $h\ge1$, a counter of value
$z>6bh$ therefore gives a path on $2h$ distinct machines with
$h$ different $A$-counters of value at least $z-6bh$.

\begingroup
\setlength{\abovedisplayskip}{5pt}
\setlength{\belowdisplayskip}{5pt}
\paragraph{Why count proposals?}
Every increase in $A_v$ requires a proposal to $v$. Counting all
proposals lets us work backwards without reconstructing assignments.
Once we have exposed the suffix after time $t$, we know the
remaining multiset. Each of its $t$ edges is equally likely to be
last, and at most $2b$ of them would propose any given vertex.
For a fixed path of $2h$ vertices this gives
\[
 \Prb(\text{proposal at time }t\text{ lies on the path}\mid
       \text{exposed suffix})\le \frac{4bh}{t}.
\]

Write $L=\log_2(2d)$. Summing over $t>\lfloor T/2^h\rfloor$ gives
$O(bh^2)$ expected late proposals to a fixed path. The path traced
by the proof depends on the assignments, so we bound the maximum
over all paths. An exponential moment bound gives $O(L+bh^2)$ in
expectation. Dividing by the $h$ large $A$-counters and accounting
for the early load and the loss along the path gives
\[
 O(bh+L/h)=O\bigl(b+\sqrt{b\log d}\bigr)
 \qquad\text{for }h=\lceil\sqrt{L/b}\rceil .
\]
The algorithm needs neither $b$ nor the split point.
\par\endgroup

\newpage
\subsection{Unequal processing times and arbitrary choices}

Suppose a job runs quickly on the busier machine and slowly on the
other. Sending it to the slower machine can reverse the imbalance,
setting up the same mistake on the next job. Even a greedy rule that
weighs both processing time and load can incur load $\Omega(\log d)$
this way in random order when the optimum is one
(Appendix~\ref{sec:general}).

\paragraph{When to stop comparing loads.}
Suppose processing times are at most one and we know a bound $B\ge1$
on the load per machine in a schedule allowed to split jobs. We aim
for load $O(Bh)$, where $h=\lceil\sqrt{L/B}\rceil$ and $L=\log_2(2d)$.
Each machine keeps two counters, called copies. Their sum is its
actual load. A copy closes at a fixed multiple of $Bh$.

Each job has a proposed machine, its \emph{primary}. The primary
offers its first copy while open and its second thereafter. Other
eligible machines offer their second copies. Among open offers we
minimize $p\,2^{hX}$, where $p$ is the processing time and $X$ the
copy's load. Closing copies limits the damage this rule can cause.

When all offers are closed, we send a job to its primary's first
copy if it has a reservation (defined below) or takes at most $1/h$
there. Otherwise we use a \emph{fallback} rule comparing the second
copies on a short list of machines that includes the primary.

\paragraph{Why two parameters matter.}
We build on the prices, lists and backward scan of Cheng et
al.~\cite{CFPT26}. On each prefix we compute machine
prices and a fractional schedule. In this schedule each job uses
only options minimizing price times processing time. Rounding gives
proposals for unreserved jobs. We set a threshold $r$ on list size
and a price factor $R$. Each list has at most $r+1$ machines. A
list with fewer than $r$ includes every option costing less than
$R$ times the minimum (Appendix~\ref{sec:prices}).

Cheng et al.\ use one parameter for both the early fraction of
arrivals in the proof and the price factor $R$. We separate these
roles. We set aside the first $2^{-h}$ fraction of arrivals in the
proof and use $R=2^{Bh}$ for the lists. This saves a factor of $B$
in the price contribution to the load bound, which takes the form
\[
 O\!\left(\frac{BL}{\log_2 R}\right)
 =
 \begin{cases}
   O(BL/h) & \text{for } R=2^h,\\
   O(L/h)=O(Bh) & \text{for } R=2^{Bh}.
 \end{cases}
\]

A larger $R$ allows more work on lists containing a given machine.
Why can we afford this? Trace fallback assignments backwards through
their lists. Each new primary encountered must already have closed
its first copy. With high probability, early jobs, reservations and
small proposals cannot account for this. Each such primary must have
accepted $\Omega(Bh)$ work from large late proposals. The rarity of
this happening at many distinct primaries offsets the larger factor
(Appendix~\ref{sec:history}). Since prices only increase, we can
compare many fallback assignments with a single fractional schedule
at each price change (Appendix~\ref{sec:charge}).

\paragraph{Repeated jobs and unknown bounds.}
Our list bounds count each type once, yet a type appearing ten times
in a prefix is ten times as likely to be last as a singleton.
We divide time into short blocks. At each block's start we compute
an auxiliary schedule of past jobs. Each past occurrence reserves one proposal for a new job of
its type in this block. The scheduler may decline it. Once reservations
run out, at least half the previous occurrences of that type were in
this block. This controls the effect of repeats
(Appendix~\ref{sec:reverse-types}). We learn the makespan and size
bounds by restarting when either estimate fails
(Appendix~\ref{sec:wrapper}).

\clearpage
\section{Preliminaries}\label{sec:model}

\paragraph{Jobs and schedules.}
There are $d\ge2$ machines and $T\ge1$ jobs. Each arriving job $e$
reveals a nonempty set $S_e\subseteq[d]$ and finite processing times
$p_{ei}>0$ for $i\in S_e$. An online algorithm must choose a machine
$\sigma(e)\in S_e$ immediately and irrevocably. For a multiset $H$ of
jobs and any assignment $\sigma$, let
\[
 M(\sigma,H)=\max_{i\in[d]}\sum_{e\in H:\,\sigma(e)=i}p_{ei},
 \qquad \OPT(H)=\min_{\sigma}M(\sigma,H).
\]
The sums count occurrences with their multiplicities. Write $M$ for
the online makespan and $P(H)=\max_{e\in H,\,i\in S_e}p_{ei}$ for the
largest eligible processing time, including options the optimum never uses.
The fractional optimum $\OF(H)$ allows a job to split its unit mass
among its eligible machines. A fraction $x_{ei}$ contributes
$p_{ei}x_{ei}$ to the load of machine $i$.

\paragraph{Unit edges.}
A unit edge is a job with two distinct eligible machines and processing
time one on each. We identify $H$ with a multigraph on $[d]$. Assigning
an edge to an endpoint is equivalent to orienting it toward that endpoint.
The load is then the indegree. The orientations used to propose an
endpoint in Section~\ref{sec:unit} serve a different purpose and may
disagree with the assignment. Each edge arrives with its endpoints in
increasing public-label order. Repeated occurrences have no identifiers
visible to the algorithm.

\paragraph{Arrival models and benchmarks.}
In random order, $H$ is fixed and its occurrences are uniformly permuted.
For i.i.d.\ arrivals, the $T$ jobs are independent draws from a fixed
law $\cD$ that is unknown to the algorithm. For competitive-ratio
statements under i.i.d.\ arrivals, we assume $\E\OPT(H)<\infty$.
The competitive ratios are
\[
 \frac{\E[M\mid H]}{\OPT(H)}\quad\text{in random order},\qquad
 \frac{\E M}{\E\OPT(H)}\quad\text{under i.i.d.\ arrivals}.
\]
All probabilities and expectations include the algorithm's randomness.
When both benchmarks occur in the same argument we write $b=\OPT(H)$
and $\bar b=\E\OPT(H)$.

\paragraph{Notation.}
We use $\log=\log_2$, write $\ln$ for the natural logarithm, and put
$L=\log(2d)$ and $L_0=\log d$. For positive functions of $d$, $x\ll y$
means $x/y\to0$. An event holds with high probability if its
probability tends to one as $d\to\infty$.

\section{A hidden graph with as many jobs as machines}\label{sec:unit-hidden}

We prove the \overview{equal} even when the algorithm knows both
the integral and fractional offline optima. We sample with replacement,
so the same edge of the graph may appear several times.

\begin{theorem}[A hidden graph with $T=d$]\label{thm:equal}
For every sufficiently large $d$ there is an integer $Q$ such that
for every randomized online algorithm there is a connected simple
graph on $[d]$ with $Q$ edges for which $T=d$ independent uniform
edge samples satisfy
\[
 \Prb\!\left(\OPT=2,\ M\ge\tfrac1{128}\sqrt{L_0}\right)=1-o(1),
 \qquad \E|\OPT-2|=o(1).
\]
The algorithm may know $d,T,Q$ and the realized values of both $\OPT$
and $\OF$ before the first arrival.
\end{theorem}

\paragraph{Why two is best possible.}
For any law on unit edges let $p_v$ be the probability that a draw
touches $v$, so $\sum_v p_v=2$. If $Z$ counts machines untouched in
$d$ independent draws, Jensen's inequality gives
$\E Z=\sum_v(1-p_v)^d\ge d(1-2/d)^d=\Omega(d)$.
Changing one draw changes $Z$ by at most two. A schedule of load one
must use every machine, so bounded differences gives
$\Prb(\OPT=1)\le\Prb(Z=0)\le e^{-\Omega(d)}$.

\paragraph{Proof of Theorem~\ref{thm:equal}.}
The construction separates the jobs that force a large online load
from those that determine the offline optimum. We build a random
\emph{core} on $n=\lfloor d/100\rfloor$ machines and choose a number
$T_0=o(n)$. The first $T_0$ draws from the core force a large online
load, yet even $3T_0$ draws fit offline at load one with high probability.
In Section~\ref{sec:equal} we add cliques on the remaining machines
so that the number of core jobs among $d$ draws falls between these
two bounds with high probability. We fix the labeled graph at the end.

\subsection{Constructing the core}\label{sec:unit-layers}
Set
\[
 h=\left\lfloor\tfrac14\sqrt{\log n}\right\rfloor,\qquad
 A=2^{4h},\qquad m=\lfloor n/A^h\rfloor .
\]
Take $n_j=mA^j$ for $0\le j<h$, and $n_h=n$. Start with $m$ roots
$V_0=[m]$. Each new layer $V_j=[n_j]\setminus[n_{j-1}]$ has at least
$(A-1)n_{j-1}$ vertices. We have $m=n^{3/4+o(1)}$.

For each $1\le j\le h$, every earlier vertex $u\in[n_{j-1}]$ independently
chooses a uniform subset of $m2^j$ neighbors in $V_j$. These choices are
independent across layers. Call $u$ the \emph{source} and its neighbor the
\emph{target}. This direction is hidden. Assign the core vertices a
uniformly random permutation of the public labels $[n]$.

The layer expansion $A$ serves two purposes. It makes collisions between
different sources rare, since $\sum_{j=1}^h4^j/A=o(1)$, and still leaves
many roots, since $A^h=2^{4h^2}\le n^{1/4}$. This is where the square
root of the logarithm enters the construction.

\paragraph{Sampling the jobs.}

Set $T_0=\sum_{j=1}^h 2^j n_{j-1}$. There are $m2^j n_{j-1}$ edges
to layer $j$, hence $Q_0=mT_0$ core edges in total. Generate a stream
of independent uniform draws conditional on the labeled core. For each
draw choose a pair $(u,j)$ with probability $2^j/T_0$ for each
$u\in[n_{j-1}]$, then choose a uniform member of its fixed neighbor set
in $V_j$. Each edge has probability $(2^j/T_0)/(m2^j)=1/Q_0$. We have
\[
  2m\le T_0\le 2^h\sum_{j=1}^h n_{j-1}
       \le n\,2^h/(A-1)=o(n).
\]

In the first $T_0$ draws each root expects $2^j$ jobs to layer $j$.
For example, among the jobs from a root to the first three layers,
the first one goes to $V_3$ with
probability $8/(2+4+8)$, conditional on seeing any. All previous jobs of
that root then went to layers that both endpoints can reach.

\subsection{Why the first \texorpdfstring{$T_0$}{T0} core jobs force a large online load}\label{sec:unit-exchange}
Fix any deterministic online rule for these $T_0$ jobs. It may use any
fixed information independent of the core and its draws. We will
later supply the optima of the jobs inside the cliques and show that
these reports are correct with high probability. We average over the
core, its labels and the draws without conditioning on connectivity.

\paragraph{Find many disjoint pairs at a fixed layer.}

Fix $j\in[h]$. For each root $u$, examine its first job to any layer
$1,\dots,j$. Keep this job as a candidate if its target $v$ lies in $V_j$.
Writing $S_j=\sum_{\ell=1}^j2^\ell$, the candidate probability is
\[
 \bigl[1-(1-S_j/T_0)^{T_0}\bigr]\frac{2^j}{S_j}
 \ \ge\ (1-e^{-2})/2\ >\ 2/5 .
\]
The number of candidates depends only on the $T_0$ independent source and
layer draws. Changing one draw affects at most two roots. By bounded
differences, the probability of fewer than $m/3$ candidates is at most
$\exp(-\Omega(m^2/T_0))$.

Discard a candidate if any job from a different source also targets $v$.
For distinct sources, the two destinations in $V_j$ are independent and
uniform after averaging over the hidden sets. Counting ordered pairs of
sample positions bounds the expected number discarded by
\[
 T_0(T_0-1)\frac{m2^j}{T_0}\frac{n_{j-1}2^j}{T_0}\frac1{|V_j|}
 \ \le\ \frac{m4^j}{A-1}.
\]
The sum over $j$ is $o(m)$. Markov's inequality and a union bound give
at least $m/4$ surviving pairs in every layer with probability $1-o(1)$.
Within each layer these pairs form a matching.

\paragraph{Swap the two endpoints without changing the observed past.}

For a surviving pair $(u,v)$, every earlier job touching $u$ or $v$ goes
to a layer $\ell>j$. In each such layer exchange their neighbor sets and
exchange their roles as sources in all sampled jobs, keeping destinations
fixed. Also swap their public labels. This preserves the probability law
because the two sources have identical rules in later layers. The set of surviving
pairs in layer $j$ and their arrival times stay fixed, since the
exchanged source records belong only to higher layers. The two swaps cancel on the entire earlier
public history, and the current job is the same unordered pair.

For this layer flip one independent fair coin per surviving pair and
apply its swap on heads. The swaps commute and preserve the matching,
so the transformed experiment has the original law. Fix the original
draw and expose the coins in order of the corresponding arrivals.
At the current pair, all later swaps preserve the history so far, as
does its own swap. Given the previous coins, the algorithm therefore
chooses a fixed public label. The current coin determines whether that
label belongs to the root, with probability $1/2$.

Consequently, for a matching of size $k$ the number of these jobs assigned
to roots in the transformed experiment has law $\operatorname{Bin}(k,1/2)$.
If $k\ge m/4$, a Chernoff bound gives at least $m/12$ assignments to roots
except with probability $\exp(-\Omega(m))$. The same bound holds in the
original experiment by invariance.
Apply this argument separately at each layer and take a union bound.
The counted jobs have distinct target layers across levels. The $m$ roots
receive at least $hm/12$ jobs in total, so $M\ge h/12$ with probability $1-o(1)$.

\subsection{Why the core fits at load one}\label{sec:unit-fit}

Write $H_t$ for the first $t$ jobs in the core stream. We show that
$\E[\OPT(H_{3T_0})-1]=o(1)$. By monotonicity, the same bound holds
for every nonempty prefix of these jobs.

\paragraph{A bound for any prescribed set of edges.}
Let $X_e$ count occurrences of $e$ in $H_{3T_0}$ in the hidden labels.
For any potential edge from $u\in[n_{j-1}]$ to $v\in V_j$, put
$W_{uv}=W_{vu}=3\cdot 2^j/|V_j|$. Set all other entries to zero.
The Frobenius norm of this symmetric matrix satisfies
\[
 \rho^2=\|W\|_F^2=18\sum_{j=1}^h\frac{n_{j-1}4^j}{|V_j|}
 \le \frac{18\sum_{j=1}^h4^j}{A-1}=o(1).
\]
For distinct prescribed edges $e\in F$ and integers $k_e\ge1$,
\[
 \Prb(X_e\ge k_e\text{ for all }e\in F)
 \le \prod_{e\in F}\bigl[W_e(3/m)^{k_e-1}\bigr].
\]
Indeed, for one source and one layer the chance of including $s$ specified
neighbors is at most $(m2^j/|V_j|)^s$ by sampling without replacement.
The other lists are independent. Conditional on inclusion, a union bound
over distinct sample positions gives a factor
$(3T_0/Q_0)^{\sum k_e}=(3/m)^{\sum k_e}$.

\paragraph{Three events that could prevent load one.}

First, delete every copy beyond the second on each edge. The expected
cost is at most $\binom{3T_0}3/Q_0^2=O(T_0/m^2)=o(1)$.

Second, break each simple cycle by deleting all copies of one of its edges.
The expected number of cycles is at most
$\sum_{\ell\ge3}\operatorname{tr}(W^\ell)/(2\ell)
\le\sum_{\ell\ge3}\rho^\ell=o(1)$, since
$\operatorname{tr}(W^\ell)\le\|W\|_{\rm op}^{\ell-2}\|W\|_F^2
\le\rho^\ell$ by symmetry.
Each cycle costs at most two deletions.

Third, in each remaining tree keep at most one doubled edge. Every pair
of distinct doubled edges in the tree gives a simple path of length at least
two whose end edges are doubled. Summing over all walks bounds the
expected number of such pairs, hence the required extra deletions, by
\[
 \frac{9}{m^2}\sum_{\ell\ge2}\mathbf1^\top W^\ell\mathbf1
 \le (9n/m^2)\rho^2/(1-\rho)=o(1).
\]
Give the two copies of a surviving doubled edge to opposite endpoints and
direct all remaining edges away from it. Use any root in an ordinary tree.
Restoring the deleted jobs adds at most one per job, proving the bound.

\paragraph{Connectivity.}
In the last layer, any two earlier vertices share a neighbor and every
target has a neighbor except with probability at most
$n^2e^{-m^2/n}+n e^{-m^2/n}=o(1)$. Indeed, each earlier vertex has at
least $m$ neighbors in a pool of size at most $n$, and there are at
least $m$ independent source lists. These two properties imply connectivity.

\paragraph{The core on its own.}
With just $T_0$ draws, we already have $\OPT=1$ and $M\ge h/12$ with
high probability, and $\E\OPT=1+o(1)$. This holds even with advance
knowledge of both optima. Fix the seed, report both optima as one
and extend the rule arbitrarily on inconsistent histories. Since
$T_0/m\to\infty$, the probability of no repeat is at most
$\exp(-(T_0-1)/(2m))=o(1)$. A repeated edge forces $\OF\ge1$,
so both reports are correct with high probability.
Averaging over the seed and then over connected labeled cores fixes
a graph for which $\Prb(M<h/12)+\E(\OPT-1)=o(1)$ with truthful reports.
A mean of exactly one is impossible for $T_0\ge3$, since three copies
of one edge occur with positive probability.

\subsection{Adding cliques to reach \texorpdfstring{$d$}{d} jobs}\label{sec:equal}

We return to the random core. We want it to receive roughly $2T_0$
jobs, leaving just over one job per machine on the remaining $D=d-n$
machines. To achieve this, we give each of those machines about $m$
neighbors.

\paragraph{Where the draws go.}
Partition these $D$ machines into $K=\lfloor D/m\rfloor$ cliques
of sizes $s_i$ differing by at most one. Join each clique by one
bridge to the same core vertex, choosing both endpoints by public
label. Since $m=o(D)$, uniformly $s_i=(1+o(1))m$. The edge count is
deterministic and satisfies
\[
 Q=Q_0+\sum_{i=1}^K\binom{s_i}{2}+K=(1+o(1))Dm/2.
\]
In $d$ independent uniform draws let $N,R_i,B$ count core jobs, jobs
internal to clique $i$, and bridge jobs, respectively. Then
\[
 \frac{\E N}{T_0}=\frac{dm}{Q}\to\frac{200}{99},\qquad
 \frac{\E R_i}{s_i}=\frac{d(s_i-1)}{2Q}\to\frac{100}{99},\qquad
 \E B=\frac{dK}{Q}=O(d/m^2)=o(1).
\]
Chernoff bounds give $\Prb(N<T_0\text{ or }N>3T_0)\le e^{-\Omega(T_0)}$,
and $\Prb(B>0)=o(1)$ by Markov's inequality. Generate the types of
the $d$ draws first, distinguishing the core, the individual cliques
and the bridges. These types are independent of the labeled core
and its stream, since the edge counts are deterministic. Within each
type draw edges independently and uniformly, using the next job
of the stream at each core arrival. Write $H=H_N$ for
the core jobs and $F$ for all jobs internal to the cliques. Empty
multisets have load zero.

\paragraph{The core still fits at load one.}
Each job beyond the first $3T_0$ adds at most one to the offline load.
Section~\ref{sec:unit-fit} therefore gives
\[
 \E[(\OPT(H)-1)_+]\le
 \E[\OPT(H_{3T_0})-1]+d\,\Prb(N>3T_0)=o(1).
\]
\paragraph{The cliques fit at load two.}
Fix a clique of size $s=s_i$. Since $100/99<1.02$, a Chernoff bound
gives $\Prb(R_i>1.02s)\le\exp(-\Omega(s))$. Conditional on $R_i=r\le1.02s$,
the $r$ jobs are independent uniform edges of the clique. By Hall's
theorem applied to jobs and two copies of each machine, load two
is feasible if every $k$-vertex set contains at most $2k$ jobs.
For $2\le k\le r/2$, the probability that some such set contains
at least $2k$ jobs is at most
\[
 a_k=\binom sk\binom r{2k}(k/s)^{4k},
\]
since each edge lies inside a given set with probability at most
$(k/s)^2$. Larger sets cannot violate the condition.

Applying the arithmetic--geometric mean inequality to the $2k$ factors
in the numerator and using $(2k)!\ge(2k/\mathrm e)^{2k}$ gives
\[
 \binom r{2k}\le
 \left(\frac{\mathrm e(r-k+1/2)}{2k}\right)^{2k}.
\]
Using $\binom sk\le(\mathrm e s/k)^k$ and $r+1/2\le1.05s$ for
large $s$, with $x=k/s$ we obtain
\[
 a_k\le\left[\frac{\mathrm e^3}{4}x(1.05-x)^2\right]^k.
\]
The bracket is at most $6x$ and has maximum
$\alpha=\mathrm e^3(1.05)^3/27<0.87$, attained at $x=1.05/3$.
Use the first bound twice and the second for the remaining factors.
Then $\sum_k a_k\le36s^{-2}\sum_{k\ge2} k^2\alpha^{k-2}=O(s^{-2})$.
Taking a union bound over the disjoint cliques, including the
exceptional counts, gives
\[
 \Prb(\OPT(F)>2)=O(d/m^3)=o(1/d),\qquad
 \E[(\OPT(F)-2)_+]=o(1),
\]
where the second estimate uses $\OPT(F)\le d$.

\paragraph{Which jobs determine the advance information?}
With high probability $B=0$, $T_0\le N\le3T_0$, $\OPT(H)\le1$ and
$\OPT(F)\le2$. On this event the cliques receive $d-N>D$ jobs,
since $3T_0=o(n)$. Thus $\OF(F)\ge(d-N)/D>1$. The core and the
cliques use disjoint machines, so
\[
 \OPT=\OPT(F)=2,\qquad \OF=\OF(F).
\]
For every sequence, restoring bridge jobs costs at most $B$, so
$(\OPT-2)_+\le(\OPT(H)-1)_++(\OPT(F)-2)_++B$.
Taking expectations and using $\Prb(\OPT<2)=o(1)$ gives $\E|\OPT-2|=o(1)$.

\paragraph{The online load and the choice of graph.}
Fix the draw types, the noncore jobs and the algorithm's random seed.
These data are independent of the core and its stream because the
bridge endpoints use public labels. Supply the algorithm with
$\OPT(F)$ and $\OF(F)$, extending its rule arbitrarily on inconsistent
histories. Whenever $N\ge T_0$, the first $T_0$ core jobs have
exactly the law in
Section~\ref{sec:unit-exchange}. Inserting the fixed intervening
jobs as they arrive gives an online rule for that experiment.
The exchange argument forces $M\ge h/12$ with probability $1-o(1)$,
uniformly over the fixed data and seed. We have not conditioned on
the reports being correct. Since $N\ge T_0$ and both reports are
correct with high probability, the bound holds with truthful advice.

Finally, $h/12\ge\sqrt{L_0}/128$ for large $d$ since
$n=\lfloor d/100\rfloor$. The core is connected with high probability
by Section~\ref{sec:unit-fit}, and the bridges connect every clique to it.
The average of
$\E[|\OPT-2|\mid G]+\Prb(M<h/12\mid G)$ over connected labeled graphs
$G$ is $o(1)$, so one fixed graph satisfies both claims of
Theorem~\ref{thm:equal}.\hfill$\square$

\subsection{Why a tree cannot serve as the unit-load core}\label{sec:tree-obstruction}

Suppose the support is a tree on $d$ machines and the $T$ jobs are
independent uniform edges. If $\E\OPT=1+o(1)$, then greedy, assigning each job to a less loaded endpoint, has
$\E M=O(1)$, even when the tree is hidden. This explains the use of shared children in the construction.

\paragraph{Triple collisions force a short horizon.}

Write $n=d-1$ and let $Z$ count triples of sample positions containing
the same edge. A triple forces $\OPT\ge2$, so $\Prb(Z>0)=o(1)$.
We claim $T=o(n^{2/3})$. Otherwise, along a subsequence we could retain
the first $t=\lfloor c n^{2/3}\rfloor\le T$ jobs for some constant $c>0$.
Their triple count $Z_t$ satisfies
\[
 \E Z_t=\binom t3/n^2\longrightarrow c^3/6,
 \qquad \E Z_t^2=O(1).
\]
For the second estimate, different triples sharing at most one position
agree internally with joint probability $n^{-4}$. Pairs sharing two
positions contribute $O(t^4/n^3)$, and identical triples contribute
$\E Z_t$. Thus $\Prb(Z>0)\ge(\E Z_t)^2/\E Z_t^2$ would stay bounded
away from zero.

\paragraph{Long paths disappear.}

Let $D$ be the maximum number of edges on a simple path of the sampled
support. The original tree has at most $d^2$ paths of each length, since
the endpoints specify a unique path. For a particular path of length $j$,
a union bound over the positions of its edges gives probability at most
$(T/n)^j$ that all are present. Consequently
\[
 \E D\le 5+\sum_{j\ge6}d^2(T/n)^j=5+o(1).
\]

\paragraph{A greedy load needs a path.}

Let $X_e$ denote the multiplicity of an edge. Start from a vertex of maximum
final greedy load. If its load is $x>0$, follow its last assigned job across
edge $e$. The other endpoint had load at least $x-1$ just before that job.

At each next vertex, ignore the edge just traversed and continue along the
last job assigned there on any other edge if one exists. The walk is a
simple path because the support is a tree. Write $e_1,\ldots,e_\ell$ for
the path edges and $y_i$ for the final load after crossing $e_i$, so
$y_1\ge M-1$.

Of the $X_{e_i}$ jobs on $e_i$, at least one went to the preceding vertex.
Thus at least $y_i-X_{e_i}+1$ assignments at the current vertex came via
other edges. Greedy implies $y_{i+1}\ge y_i-X_{e_i}$ whenever we continue.
At the last vertex $y_\ell\le X_{e_\ell}-1$. Summing gives
\[
 M\le \sum_{i=1}^\ell X_{e_i}\le 2D+\sum_e\max(X_e-2,0).
\]

The expected excess multiplicity is at most $\E Z=\binom T3/n^2=o(1)$.
This proves the asserted constant bound. Sharing children in the layered
construction removes the unique-path restriction on the support graph.
\hfill$\square$

\section{Unit edges in random order}\label{sec:unit}

The \overview{unit} bounds the expected makespan.
We also bound the probability of a large deviation for every fixed
multiset, including multisets with repeated edges.

\begin{theorem}[Unit edges in random order]\label{thm:unit}
The deterministic greedy algorithm on two copies per machine described
below requires only $d$ as prior information.
For every nonempty multiset $H$ of unit edges in uniformly random
order, with $b=\OPT(H)$, its makespan satisfies
\[
 \E[M\mid H]\le40(b+\sqrt{bL}),\qquad
 \Prb\!\left(M>84(b+\sqrt{bL})\mid H\right)\le(2d)^{-10}.
\]
\end{theorem}

Each machine $v$ has two virtual copies. Their loads $A_v$ and $Z_v$
count jobs assigned to $v$ as the proposed endpoint and as the
alternative endpoint, respectively. Both counters start at zero.
The physical load is $A_v+Z_v$.

\subsection{Algorithm}

We use the minimum-degree peeling order
(see, e.g.,~\cite{BKPPS17}). For a multigraph $F$,
repeatedly delete a vertex of minimum
current degree, breaking ties by label. Orient each edge from
its earlier-deleted endpoint to its later-deleted endpoint.
Denote this orientation by $\mathcal O(F)$.

On arrival of $e_t$, let $H_t$ be the multigraph of the first $t$
edges, including $e_t$. Write $\pi_t\to\rho_t$ for the orientation
of $e_t$ in $\mathcal O(H_t)$. The earlier-deleted endpoint $\pi_t$
is the proposal. Using the current counters, apply the rule
\[
 \begin{cases}
 \text{assign to $\pi_t$ and increment $A_{\pi_t}$}
     &\text{if } A_{\pi_t}\le Z_{\rho_t},\\
 \text{assign to $\rho_t$ and increment $Z_{\rho_t}$}
     &\text{otherwise.}
 \end{cases}
\]
We can stop peeling as soon as one endpoint of $e_t$ is deleted.
Recomputing the order never changes an earlier assignment.

\paragraph{A five-job example.}
Consider the sequence $(1,2),(1,2),(2,3),(1,3),(1,2)$.
The first four proposals are $1,1,3,3$ and the assignments are
$1,2,3,1$. Machine~1 now has $(A_1,Z_1)=(1,1)$ and machine~2 has
$(A_2,Z_2)=(0,1)$. For the last job, peeling first removes machine~3,
then breaks the tie in favor of machine~1. Since $A_1=Z_2=1$, the
rule sends this job to machine~1 even though machine~2 has smaller
total load. The comparison lets us trace a large counter to a large
counter of the opposite kind.

\subsection{Analysis}

\begin{proof}[Proof of Theorem~\ref{thm:unit}]
Fix the multiset $H$ and distinguish parallel occurrences for the
analysis. All expectations and probabilities condition on $H$.

For any $S\subseteq[d]$ at most $b|S|$ edges have both endpoints in
$S$, since all these edges must be assigned within $S$. Every nonempty subgraph of $H$ has average degree at most $2b$.
Thus for every $F\subseteq H$, the orientation $\mathcal O(F)$ is
acyclic with
\[
\max_v\deg^+_{\mathcal O(F)}(v)\le2b.
\]
In particular this holds for every prefix $H_t$ and for the final graph $H$.
For $C\in\{A,Z\}$ write $C_v(t)$ for the counter after $t$ arrivals
and $\bar C$ for the opposite type, so $\bar A=Z$ and $\bar Z=A$.
Put
\[
 z=\max_{v,\,C\in\{A,Z\}} C_v(T),\qquad
 M=\max_v\bigl(A_v(T)+Z_v(T)\bigr)\le2z.
\]

\paragraph{An alternating path of large counters.}
Suppose $C_v(T)\ge3b$. Among the last $3b$ increments of this
particular counter, at most $2b$ come from edges directed out of $v$
in $\mathcal O(H)$. Choose one of the remaining edges, say
$e_t=u\to v$ in $\mathcal O(H)$. Its direction in $\mathcal O(H_t)$
may differ. In either case the counter that competed with $C_v$
at time $t$ was $\bar C_u$. Greedy therefore gives
\[
 C_v(T)-3b\le C_v(t-1)\le\bar C_u(t-1)\le\bar C_u(T).
\]

Fix an integer $h\ge1$. If $z>6bh$, start at a counter attaining $z$
and repeat this step, each time continuing from the competing counter.
Its final value drops by at most $3b$ per step, so we can take $2h-1$
steps. The edges form a directed path $v_{2h}\to\cdots\to v_1$ in
$\mathcal O(H)$. Acyclicity makes the $2h$ vertices distinct, and
the counter types alternate. Hence exactly $h$ of the tracked counters
are of type $A$, each with final value at least $z-6bh$.
Figure~\ref{fig:path} shows the two roles of the orientation.

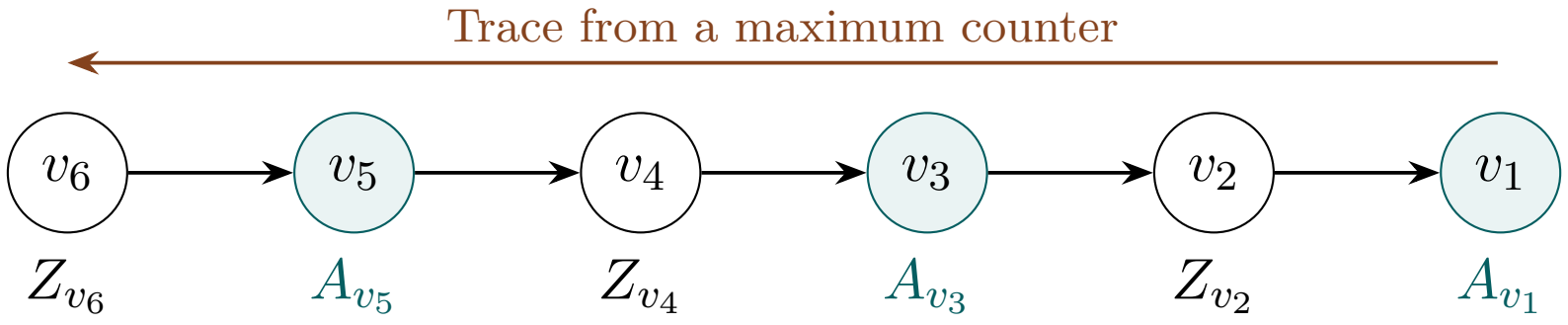
\begin{figure}[htbp]
\centering
\begin{tikzpicture}[x=1.92cm,y=.8cm,
  base/.style={circle,minimum size=8mm,inner sep=1pt,draw},
  patharr/.style={-{Stealth[length=2.1mm]},line width=.7pt}]
\foreach \i in {1,...,6}{
  \pgfmathsetmacro{\xx}{6-\i}
  \ifodd\i
   \node[base,fill=faint,draw=linkink] (v\i) at (\xx,0) {$v_{\i}$};
   \node[text=linkink] at (\xx,-.95){$A_{v_{\i}}$};
  \else
   \node[base] (v\i) at (\xx,0) {$v_{\i}$};
   \node at (\xx,-.95){$Z_{v_{\i}}$};
  \fi
}
\foreach \i/\j in {6/5,5/4,4/3,3/2,2/1}{\draw[patharr] (v\i)--(v\j);}
\draw[patharr,accent] (4.99,.92)--node[midway,above,font=\footnotesize]
{Trace from a maximum counter} (0,.92);
\end{tikzpicture}
\caption{A path for $h=3$ starting with $A_{v_1}$. The arrows between
vertices are the final orientation. The proof walks against them. Each
traversed edge compared the two counters shown below its endpoints
when it arrived.}
\label{fig:path}
\end{figure}

\paragraph{Splitting the arrivals.}
Put $m=\lfloor T/2^h\rfloor$. Let $\mathcal P$ be the set of all
directed paths in $\mathcal O(H)$ on at most $2h$ vertices, including
single vertices. Put
\[
R=\max_{v,\,C\in\{A,Z\}} C_v(m),
\qquad
Q=\max_{\gamma\in\mathcal P}
\sum_{t=m+1}^T\one\{\pi_t\in V(\gamma)\}.
\]
For $z>6bh$, each of the $h$ large $A$-counters on the path was at
most $R$ at time $m$. Every subsequent increment required a proposal
to that vertex. Thus
\[
Q\ge h(z-6bh-R)
\qquad\Longrightarrow\qquad
z\le6bh+R+\frac Qh.
\]
The bound also holds trivially when $z\le6bh$. It separates the
early \emph{assigned load} $R$ from the late \emph{proposal count}
$Q$. We can count proposals backwards without reconstructing the
assignments at those times.

\paragraph{A common estimate.}
For counters $x_1,\ldots,x_n$, initially zero, put
$W=\sum_i2^{x_i}$. If at each step $t$ the conditional
expected increase in $W$ is at most $c_tW$ for deterministic
$c_t\ge0$, iteration and Jensen's inequality give
\[
\E\max_i x_i
\le\log\E W_{\mathrm{final}}
\le\log n+\sum_t\log(1+c_t)
\le\log n+2\sum_t c_t.
\]

\paragraph{Early loads.}
Fix an optimal assignment $o$ of $H$ and put
$W=\sum_v(2^{hA_v}+2^{hZ_v})$. For the next edge $e$, one of the
two competing counters belongs to $o(e)$. The algorithm increments
a counter no larger than that one, so
\[
 \Delta W\le (2^h-1)\bigl(2^{hA_{o(e)}}+2^{hZ_{o(e)}}\bigr).
\]
Each vertex is the optimal endpoint of at most $b$ remaining
occurrences. Thus
for $j<m$
\[
\E[\Delta W\mid e_1,\ldots,e_j]
\le\frac{(2^h-1)b}{T-j}W
\le\frac{(2^h-1)b}{T-m}W.
\]
Since $W$ starts at $2d$ and $2^hm\le T$, the common estimate gives
\[
h\E R\le\log\E 2^{hR}\le L+2b\frac{(2^h-1)m}{T-m}\le L+2b.
\]

\paragraph{Late proposals.}
Reveal $e_T,\ldots,e_{m+1}$ in this order. Let $q_\gamma$ count
the proposals to $V(\gamma)$ revealed so far and put
$W=\sum_{\gamma\in\mathcal P}2^{q_\gamma}$.

Before revealing $e_t$ we know $H_t$ by subtracting the exposed
suffix from $H$. We can likewise reconstruct every later prefix and
its proposal, so all current $q_\gamma$ are determined. Conditional on
this suffix, $e_t$ is uniform among the $t$ occurrences of $H_t$. Since $\pi_t$ is the tail of $e_t$ in $\mathcal O(H_t)$, we have
\[
\Prb(\pi_t\in V(\gamma)\mid e_{t+1},\ldots,e_T)
\le\frac{2b|V(\gamma)|}{t}
\le\frac{4bh}{t}.
\]
A proposal to $V(\gamma)$ doubles its weight $2^{q_\gamma}$. Hence
\[
\E[\Delta W\mid e_{t+1},\ldots,e_T]
\le\sum_{\gamma\in\mathcal P}2^{q_\gamma}\frac{4bh}{t}
=\frac{4bh}{t}W.
\]
Since $m=\lfloor T/2^h\rfloor$, halving $T$ successively gives
\[
\sum_{t=\lfloor n/2\rfloor+1}^n\frac1t
\le\frac{\lceil n/2\rceil}{\lfloor n/2\rfloor+1}\le1
\qquad\Longrightarrow\qquad
\sum_{t=m+1}^T\frac1t\le h.
\]
Counting vertex paths from their first vertex and using $2b\le2^b$, we get
\[
|\mathcal P|\le d\sum_{j=0}^{2h-1}(2b)^j
\le d(2b)^{2h}\le d\,2^{2bh}.
\]
The common estimate gives
\[
\E Q\le\log\E 2^Q\le\log|\mathcal P|+8bh\sum_{t=m+1}^T\frac1t
\le L+10bh^2.
\]

\paragraph{Conclusion.}
Combining the bounds
\[
\E[M\mid H]\le2\left(6bh+\E R+\frac{\E Q}{h}\right)
\le32bh+\frac{4b+4L}{h}
\le36bh+\frac{4L}{h}.
\]
Taking $h=\lceil\sqrt{L/b}\rceil$ gives
$bh\le b+\sqrt{bL}$ and $L/h\le\sqrt{bL}$. Hence
\[
\E[M\mid H]\le40\bigl(b+\sqrt{bL}\bigr).
\]
For the tail bound, use Markov's inequality on the same two
exponential moments. Except with probability at most
$2\cdot 2^{-11L}\le(2d)^{-10}$ we have
\[
 hR\le12L+2b,\qquad Q\le12L+10bh^2.
\]
On this event $M\le36bh+48L/h\le84(b+\sqrt{bL})$.
\end{proof}

\paragraph{Independent sampling.}
For i.i.d.\ jobs every permutation of the realized multiset is equally
likely. Applying Theorem~\ref{thm:unit} conditionally and using Jensen's
inequality gives
\begin{equation}\label{eq:unit-iid}
 \E M\le40\bigl(\bar b+\sqrt{\bar b L}\bigr),
 \qquad \bar b=\E\OPT(H).
\end{equation}
Since $\bar b\ge1$ for unit edges, this upper bound and
Theorem~\ref{thm:equal} give the tight $\Theta(\sqrt{\log d})$ ratio
for hidden graphs, both for arbitrary horizons and for $T=d$.

\section{Consequences and generalizations}\label{sec:consequences}

Conditioning on the multiset works in two directions. An upper bound
for every multiset can be averaged over i.i.d.\ draws. A joint lower
bound for online and offline load lets us select a single hard multiset.

\subsection{The random-order lower bound}

The random-order claim in the \overview{iid} follows from the joint
probability bound in Theorem~\ref{thm:iid}(ii) in Appendix~\ref{sec:lower-general}.
Knowing only the mean optimum would leave the optimum of the selected
multiset undetermined.

\begin{corollary}[Random order at a prescribed optimum]\label{cor:ro}
For all sufficiently large $d$, every integer $1\le b\le L_0$ and
every randomized online algorithm, there is a multiset $H$ of unit
edges on $d$ machines with $\OPT(H)=b$ such that in uniformly random
order
\[
 \Prb\!\left(M\ge\tfrac1{128}\sqrt{bL_0}\mid H\right)=1-o(1).
\]
The algorithm may know the horizon and both offline optima.
\end{corollary}
\begin{proof}
Fix the randomized algorithm. If it assumes the promise $\OPT=b$,
extend its rule arbitrarily outside that promise. Apply
Theorem~\ref{thm:iid}(ii) to this algorithm with truthful advance
information and fix the resulting labeled graph with $Q$ edges.

Let $H$ be the sampled multiset, with edge multiplicities $n_e$.
Each of the $T!/\prod_e n_e!$ distinct sequences realizing $H$ has
probability $Q^{-T}$ before conditioning. Given $H$, each therefore
has probability $(\prod_e n_e!)/T!$, exactly as in a uniform
permutation of the occurrences. Both optimum reports are determined
by $H$, and the algorithm's random seed remains independent of the order.
Thus $f(H)=\Prb(M<\sqrt{bL_0}/128\mid H)$ is the failure probability
in random order, including the algorithm's coins.
By the joint guarantee,
\[
 \E[f(H)\mid\OPT(H)=b]
 =\frac{\Prb(M<\sqrt{bL_0}/128,\ \OPT(H)=b)}
             {\Prb(\OPT(H)=b)}=o(1).
\]
Some multiset of optimum $b$ attains at most this average.
\end{proof}

The support graph in Theorem~\ref{thm:iid}(ii) is connected and simple.
The selected multiset may omit some of its edges and repeat others.
The corollary concerns the usual random-order model with repetitions.

\subsection{Independent arrivals and the tight ratio}

We now derive the i.i.d.\ guarantee in the \overview{general} from
Theorem~\ref{thm:general} in Appendix~\ref{sec:general}. We include
the unit-edge estimate~\eqref{eq:unit-iid} for comparison.

\begin{corollary}[Unknown i.i.d.\ arrivals]\label{cor:iid}
For $T$ independent jobs from any common distribution, set
$\bar b=\E\OPT(H)$ and $\bar s=\E\min\{\OPT(H),P(H)\}$.
The algorithms of Theorems~\ref{thm:unit} and~\ref{thm:general}
respectively give
\[
 \E M\le40(\bar b+\sqrt{\bar b L})\quad\text{for unit edges},
 \qquad
 \E M\le C(\bar b+\sqrt{\bar b\,\bar s L})\quad\text{in general}.
\]
In particular, if every eligible processing time is at most one,
then $\E M=O(\bar b+\sqrt{\bar b\log d})$.
\end{corollary}
\begin{proof}
Conditional on the multiset $H$, every ordering is equally likely.
Apply the corresponding random-order theorem. Jensen's inequality
bounds $\E\sqrt{\OPT(H)}$ by $\sqrt{\bar b}$, and Cauchy--Schwarz
bounds $\E\sqrt{\OPT(H)\min\{\OPT(H),P(H)\}}$ by
$\sqrt{\bar b\,\bar s}$.
\end{proof}

For unit edges, combine Corollary~\ref{cor:ro} in random order and
Theorem~\ref{thm:iid}(i) in the unknown i.i.d.\ model with the
corresponding upper bounds. Since $M\ge\OPT$ on every realization,
the optimal worst-case ratio is
\[
 \boxed{\displaystyle \Theta\!\left(1+\sqrt{\frac{\log d}{b}}\right)}
\]
for integer $b=\OPT(H)\ge1$ in random order and real $b=\E\OPT(H)\ge2$
under unknown i.i.d.\ arrivals. For $b>L_0$ the constant lower bound
suffices. Every such integer optimum is attained by $2b$ copies of one
edge. To realize a real mean $b>L_0$, take $2\lceil b\rceil$ draws from
a law on two disjoint edges. As the mass of the first edge varies from
$1/2$ to one, the mean optimum varies continuously from
$\lceil b\rceil/2+O(\sqrt b)$ to $\lceil b\rceil$.
Part~(ii) of Theorem~\ref{thm:iid} at $b=1$ also gives a sequence
of means tending to one. We make no interpolation claim for unit
edges at every exact mean in $(1,2)$.

For an unknown distribution and arbitrary processing times,
$\bar s\le\bar b$ in Corollary~\ref{cor:iid} gives a competitive
ratio of $O(\sqrt{\log d})$. Theorem~\ref{thm:equal} shows that this
is tight even for $d$ uniform draws from a hidden graph on $d$ machines.
For a different horizon, Theorem~\ref{thm:iid}(i) at $b=2$ shows
that it suffices to hide the labeling of a distribution that the
algorithm otherwise knows.

\subsection{A bound on every eligible processing time}\label{sec:cap}

The random-order and unknown i.i.d.\ bounds also give a scale-invariant
description of the worst-case ratio. A bound on processing times is a
restriction on the instances. The algorithm need not know it.

\begin{corollary}\label{cor:cap}
Fix $p_*>0$ and $b>0$. Over instances with $p_{ei}\le p_*$ for every
eligible option, the optimal worst-case ratio $\E M/b$ is
\[
 \Theta\!\left(1+\sqrt{\min\{1,p_*/b\}\log d}\right)
\]
for sufficiently large $d$, both in random order with $\OPT=b$ and
under unknown i.i.d.\ arrivals with $\E\OPT=b$. The horizon may vary.
\end{corollary}
\begin{proof}
For the upper bound use Theorem~\ref{thm:general} and
Corollary~\ref{cor:iid}, observing that
$\E\min\{\OPT,P\}\le\min\{b,p_*\}$ in the i.i.d.\ case.
For the lower bound put $k=\max\{2,\lceil b/p_*\rceil\}$.
If $k\le\log d$, apply Corollary~\ref{cor:ro} or Theorem~\ref{thm:iid}(i) with
integral benchmark and target $k$. Scale every processing time by
$b/k\le p_*$. This scales both the optimum and the online load by
the same factor, since any algorithm on scaled jobs can be simulated
on the unit jobs. The ratio is at least $\Omega(\sqrt{(\log d)/k})$,
and $k\le2\max\{1,b/p_*\}$. If $k>\log d$, the claimed ratio is
constant and $M\ge\OPT$ suffices. In this case $2k$ identical jobs
of size $b/k$ on the same two machines realize the target exactly.
\end{proof}

\section*{Disclosure of AI assistance}
\addcontentsline{toc}{section}{Disclosure of AI assistance}
We used OpenAI's generative AI tools to search the literature, develop
and simplify constructions and proofs, check mathematical arguments,
and draft and revise the manuscript. We take full responsibility for
the entire paper, including the correctness of all results and proofs
and the accuracy of all citations.

\clearpage
\begingroup
\small
\phantomsection
\addcontentsline{toc}{section}{References}
\bibliographystyle{plainurl}
\bibliography{ref}

\begin{thebibliography}{10}

\bibitem{AFGS22}
C.~J. Argue, Alan~M. Frieze, Anupam Gupta, and Christopher Seiler.
\newblock Learning from a sample in online algorithms.
\newblock In {\em Advances in Neural Information Processing Systems},
  volume~35, pages 13852--13863, 2022.
\newblock \href {https://doi.org/10.52202/068431-1007}
  {\path{doi:10.52202/068431-1007}}.

\bibitem{AAFPW97}
James Aspnes, Yossi Azar, Amos Fiat, Serge Plotkin, and Orli Waarts.
\newblock On-line routing of virtual circuits with applications to load
  balancing and machine scheduling.
\newblock {\em Journal of the ACM}, 44(3):486--504, 1997.
\newblock \href {https://doi.org/10.1145/258128.258201}
  {\path{doi:10.1145/258128.258201}}.

\bibitem{ABKU99}
Yossi Azar, Andrei~Z. Broder, Anna~R. Karlin, and Eli Upfal.
\newblock Balanced allocations.
\newblock {\em SIAM Journal on Computing}, 29(1):180--200, 1999.
\newblock \href {https://doi.org/10.1137/S0097539795288490}
  {\path{doi:10.1137/S0097539795288490}}.

\bibitem{ANR95}
Yossi Azar, Joseph Naor, and Raphael Rom.
\newblock The competitiveness of on-line assignments.
\newblock {\em Journal of Algorithms}, 18(2):221--237, 1995.
\newblock \href {https://doi.org/10.1006/jagm.1995.1008}
  {\path{doi:10.1006/jagm.1995.1008}}.

\bibitem{BF24}
Nikhil Bansal and Ohad Feldheim.
\newblock The power of two choices in graphical allocation.
\newblock {\em SIAM Journal on Computing}, 2024.
\newblock Special section on STOC 2022.
\newblock \href {https://doi.org/10.1137/22M1541800}
  {\path{doi:10.1137/22M1541800}}.

\bibitem{BPSS26}
Nikhil Bansal, Milind Prabhu, Sahil Singla, and Siddharth~M. Sundaram.
\newblock Online graph balancing and the power of two choices.
\newblock In {\em Proceedings of the 67th IEEE Symposium on Foundations of
  Computer Science (FOCS)}, 2026.
\newblock \href {https://arxiv.org/abs/2604.04159} {\path{arXiv:2604.04159}}.

\bibitem{BKPPS17}
Aaron Bernstein, Tsvi Kopelowitz, Seth Pettie, Ely Porat, and Clifford Stein.
\newblock Simultaneously load balancing for every {$p$}-norm, with
  reassignments.
\newblock In {\em 8th Innovations in Theoretical Computer Science Conference
  (ITCS)}, volume~67 of {\em Leibniz International Proceedings in Informatics},
  pages 51:1--51:14, 2017.
\newblock \href {https://doi.org/10.4230/LIPIcs.ITCS.2017.51}
  {\path{doi:10.4230/LIPIcs.ITCS.2017.51}}.

\bibitem{CFPT26}
Xin Cheng, Michal Feldman, Bo~Peng, and Zhihao~Gavin Tang.
\newblock Optimal random-order load balancing on unrelated machines.
\newblock Hexagon preprint 2612.04375v1, December 2026.
\newblock URL: \url{https://hexagonmath.org/2612.04375v1}.

\bibitem{CJP26}
Xin Cheng, Jianhao Jia, and Bo~Peng.
\newblock Optimal online load balancing on unrelated machines with {i.i.d.}
  arrivals.
\newblock Hexagon preprint 2612.12540v1, December 2026.
\newblock URL: \url{https://hexagonmath.org/2612.12540v1}.

\bibitem{CP25}
Ilan~Reuven Cohen and Debmalya Panigrahi.
\newblock A learning-augmented approach to online allocation problems.
\newblock In {\em Advances in Neural Information Processing Systems},
  volume~38, pages 180353--180382, 2025.
\newblock \href {https://doi.org/10.52202/085713-5425}
  {\path{doi:10.52202/085713-5425}}.

\bibitem{FSW26}
Matthew Faw, Sahil Singla, and Yifan Wang.
\newblock Online allocation using few samples.
\newblock Preprint, 2026.
\newblock \href {https://arxiv.org/abs/2609.17343} {\path{arXiv:2609.17343}}.

\bibitem{Godfrey08}
P.~Brighten Godfrey.
\newblock Balls and bins with structure: Balanced allocations on hypergraphs.
\newblock In {\em Proceedings of the 19th Annual ACM-SIAM Symposium on Discrete
  Algorithms (SODA)}, pages 511--517, 2008.
\newblock URL: \url{https://pbg.web.engr.illinois.edu/papers/ballsnbins.pdf}.

\bibitem{GMP23}
Catherine Greenhill, Bernard Mans, and Ali Pourmiri.
\newblock Balanced allocation on hypergraphs.
\newblock {\em Journal of Computer and System Sciences}, 138:103459, 2023.
\newblock \href {https://doi.org/10.1016/j.jcss.2023.05.004}
  {\path{doi:10.1016/j.jcss.2023.05.004}}.

\bibitem{GM16}
Anupam Gupta and Marco Molinaro.
\newblock How the experts algorithm can help solve {LPs} online.
\newblock {\em Mathematics of Operations Research}, 41(4):1404--1431, 2016.
\newblock \href {https://doi.org/10.1287/moor.2016.0782}
  {\path{doi:10.1287/moor.2016.0782}}.

\bibitem{GM26}
Anupam Gupta and Marco Molinaro.
\newblock Learning packing and covering from samples.
\newblock In {\em Proceedings of the 37th Annual ACM-SIAM Symposium on Discrete
  Algorithms (SODA)}, pages 1239--1267, 2026.
\newblock \href {https://doi.org/10.1137/1.9781611978971.48}
  {\path{doi:10.1137/1.9781611978971.48}}.

\bibitem{Hak65}
S.~L. Hakimi.
\newblock On the degrees of the vertices of a directed graph.
\newblock {\em Journal of the Franklin Institute}, 279(4):290--308, 1965.
\newblock \href {https://doi.org/10.1016/0016-0032(65)90340-6}
  {\path{doi:10.1016/0016-0032(65)90340-6}}.

\bibitem{IKLPP24}
Sungjin Im, Ravi Kumar, Shi Li, Aditya Petety, and Manish Purohit.
\newblock Online load and graph balancing for random order inputs.
\newblock In {\em Proceedings of the 36th ACM Symposium on Parallelism in
  Algorithms and Architectures (SPAA)}, pages 491--497, 2024.
\newblock \href {https://arxiv.org/abs/2405.07949} {\path{arXiv:2405.07949}},
  \href {https://doi.org/10.1145/3626183.3659983}
  {\path{doi:10.1145/3626183.3659983}}.

\bibitem{KP06}
Krishnaram Kenthapadi and Rina Panigrahy.
\newblock Balanced allocation on graphs.
\newblock In {\em Proceedings of the 17th Annual ACM-SIAM Symposium on Discrete
  Algorithms (SODA)}, pages 434--443, 2006.
\newblock \href {https://arxiv.org/abs/cs/0510086} {\path{arXiv:cs/0510086}}.

\bibitem{KRTV18}
Thomas Kesselheim, Klaus Radke, Andreas T{\"o}nnis, and Berthold V{\"o}cking.
\newblock Primal beats dual on online packing {LPs} in the random-order model.
\newblock {\em SIAM Journal on Computing}, 47(5):1939--1964, 2018.
\newblock \href {https://doi.org/10.1137/15M1033708}
  {\path{doi:10.1137/15M1033708}}.

\bibitem{LLMV20}
Silvio Lattanzi, Thomas Lavastida, Benjamin Moseley, and Sergei Vassilvitskii.
\newblock Online scheduling via learned weights.
\newblock In {\em Proceedings of the 31st Annual ACM-SIAM Symposium on Discrete
  Algorithms (SODA)}, pages 1859--1877, 2020.
\newblock \href {https://doi.org/10.1137/1.9781611975994.114}
  {\path{doi:10.1137/1.9781611975994.114}}.

\bibitem{LST90}
Jan~Karel Lenstra, David~B. Shmoys, and {\'E}va Tardos.
\newblock Approximation algorithms for scheduling unrelated parallel machines.
\newblock {\em Mathematical Programming}, 46:259--271, 1990.
\newblock \href {https://doi.org/10.1007/BF01585745}
  {\path{doi:10.1007/BF01585745}}.

\bibitem{LX21}
Shi Li and Jiayi Xian.
\newblock Online unrelated machine load balancing with predictions revisited.
\newblock In {\em Proceedings of the 38th International Conference on Machine
  Learning (ICML)}, volume 139 of {\em Proceedings of Machine Learning
  Research}, pages 6523--6532, 2021.
\newblock URL: \url{https://proceedings.mlr.press/v139/li21w.html}.

\bibitem{Mol17}
Marco Molinaro.
\newblock Online and random-order load balancing simultaneously.
\newblock In {\em Proceedings of the 28th Annual ACM-SIAM Symposium on Discrete
  Algorithms (SODA)}, pages 1638--1650, 2017.
\newblock \href {https://arxiv.org/abs/1610.07639} {\path{arXiv:1610.07639}},
  \href {https://doi.org/10.1137/1.9781611974782.108}
  {\path{doi:10.1137/1.9781611974782.108}}.

\bibitem{ST93}
David~B. Shmoys and {\'E}va Tardos.
\newblock An approximation algorithm for the generalized assignment problem.
\newblock {\em Mathematical Programming}, 62:461--474, 1993.
\newblock \href {https://doi.org/10.1007/BF01585178}
  {\path{doi:10.1007/BF01585178}}.

\bibitem{WXZ26}
Wenqian Wang, Chenyang Xu, and Yuhao Zhang.
\newblock Random-order scheduling on unrelated machines.
\newblock Manuscript, 2026.
\newblock URL: \url{https://github.com/denil1111/random-order-scheduling}.

\bibitem{Wang26}
Yuanhongde Wang.
\newblock Online graph balancing with an unknown base graph.
\newblock Zenodo preprint, version 1.1.0, December 2026.
\newblock \href {https://doi.org/10.5281/zenodo.25142424}
  {\path{doi:10.5281/zenodo.25142424}}.

\end{thebibliography}
\endgroup

\clearpage
\appendix
\section{Lower bounds at general offline load}\label{sec:lower-general}

Part~(i) gives the i.i.d.\ bound in the \overview{iid}. Part~(ii)
yields the random-order bound via Corollary~\ref{cor:ro}.
For $b>\log d$, $M\ge\OPT$ suffices (Section~\ref{sec:consequences}).

\begin{theorem}[Lower bounds for general offline load]\label{thm:iid}
For sufficiently large $d$ the following hold for unit edges.
\begin{enumerate}
\item[\textup{(i)}] \textbf{Exact mean.} Fix a real $2\le b\le L_0$ and
choose $B\in\{\OPT,\OF\}$. There are a deterministic horizon $T$ and a
law positive on every pair such that for each randomized algorithm
some relabeling of this law satisfies
\[
 \E B=b,\qquad \Prb\!\left(M\ge\tfrac1{128}\sqrt{bL_0}\right)\ge1-d^{-10}.
\]
The law is calibrated separately for each benchmark. The algorithm may
know the law up to relabeling.
\item[\textup{(ii)}] \textbf{Uniform sampling.} For every integer $1\le b\le L_0$
there are deterministic $T,Q$ such that for each randomized algorithm
some connected simple graph on $[d]$ with $Q$ edges gives, under $T$
independent uniform draws,
\begin{gather*}
 \Prb\!\left(\OPT=b,\ M\ge\tfrac1{128}\sqrt{bL_0}\right)=1-o(1),\\
 \E|\OPT-b|+\E|\OF-b|=o(1).
\end{gather*}
The algorithm may know $Q$, and the graph is hidden.
\end{enumerate}
In both parts the algorithm may know $d,T,b$ and both realized optima.
The labeled distribution is fixed before the draws.
\end{theorem}

The same online argument applies to both laws. It uses a likelihood
ratio in place of the exact symmetry in Section~\ref{sec:unit-exchange}.
We calibrate the offline optimum of each law separately. In part~(i),
$B$ denotes the chosen benchmark. All asymptotic estimates are uniform
over the indicated range of $b$.

\subsection{A common layered construction}\label{sec:core}
Choose the following integers, with slack in the constants for the counting bounds.
\[
 r=\max\{1,\min(\lfloor b/2\rfloor,\lfloor L_0/1024\rfloor)\},\quad
 h=\left\lfloor\sqrt{L_0/(1024r)}\right\rfloor,\quad
 w=rh,\quad N=2^{50w},\quad R=2^{8w}.
\]
Since $\lfloor L_0/1024\rfloor\ge1$ for sufficiently large $d$,
we have $h\ge1$, $rh^2\le L_0/1024$ and $w\to\infty$. For $b\le L_0/512$,
we have $r\ge b/4$, so $w\ge \sqrt{bL_0}/128$.
Start with $s=\lceil d^{0.7}\rceil$ roots. At layer $j=1,\ldots,h$, let $s_{j-1}$
be the number of centers so far, starting with $s_0=s$. Add $Ns_{j-1}$
new centers $D_j$ and a disjoint pool $H_j$ of $m_j=Rs_{j-1}$ hubs. Set
$s_j=(N+1)s_{j-1}$. Only centers participate in subsequent layers.
The core uses at most $2s_h\le 2s\,2^{51rh^2}<d^{0.76}$ vertices.
Hide the center roles by a uniform permutation of their public labels.

A root with $r$ assignments at each layer accumulates load $w$.
We use this argument for $b\le L_0/512$. For $b>L_0/512$, the benchmark
itself has the right order, and we give an explicit high-probability
argument in Appendix~\ref{sec:exact-law} for the exact-mean case and
Appendix~\ref{sec:fixed-support} for uniform draws.

\paragraph{The jobs in the core.}
Use an integer horizon $s\le T\le d^{0.8}$. At each independent draw, a
particular center $v$ produces a job to pool $H_j$ with probability
$c\nu_{vj}/T$, where $1/2\le c\le1$ is common to all center--pool pairs and
\[
 \nu_{vj}=\begin{cases}
 \lambda_j=r2^j & v\text{ was present before layer }j,\\
 \gamma=r2^{-30h} & v\in D_j,\\
 0 & v\text{ was added later}.
 \end{cases}
\]
Within its pool the center samples uniformly from either the entire pool
or a fixed hidden subset. Additional jobs are generated independently of
the hidden permutation. Each draw first chooses a center and pool or the
additional part, then samples the corresponding pair. We call draws of
the former kind \emph{core jobs}. Only the two public labels are revealed.

Let $a=2^{\lfloor0.6L_0\rfloor}$ and
$\mu=\sum_{j=1}^h s_{j-1}(\lambda_j+N\gamma)$.
This is an integer since $50w\ge30h$. We have $s\le\mu\le d^{0.77}$
from $s_h<d^{0.76}$ and $\max_j\lambda_j=d^{o(1)}$.
Indeed, the number of core center--pool pairs is at most $hs_h$,
and $h\max_j\lambda_j=d^{o(1)}$. The core has total probability $c\mu/T$.

\paragraph{The law for an exact mean.}
Set $T=\mu$ and $c=1-\delta/T$ for $0\le\delta\le8b$.
Use full pools. With the remaining probability $\delta/T$, independently
sample either one fixed pair or a uniform pair of public labels, each with
probability $1/2$. Choose the fixed pair among hubs. These additional jobs
are invariant under relabeling centers.
Here $c\ge1/2$ for large $d$. We choose $\delta$ after bounding the
expected offline load of the core.

\paragraph{The uniform graph.}
Independently for each nonzero center--pool pair
choose a uniform set of $a\nu_{vj}$ neighbors in $H_j$. The sizes are
integers between $d^{0.6-o(1)}$ and $d^{0.6+o(1)}$, so all fit and
$a\gamma\ge2r$. For $b\ge2$ add a disjoint clique of size $n=O(ba)$
chosen in Appendix~\ref{sec:clique}. For $b=1$ omit it. Form a path through all remaining
vertices. Join each added component by one edge to a fixed hub.
For the deterministic edge count $Q$, take $T=\lfloor Q/a\rfloor$ and
$c=aT/Q$. Then $s\le T\le d^{0.8}$ and $c\ge1/2$. The extra components
and bridges have no center labels.
Indeed the core has $a\mu$ edges and
$Q=a\mu+O(b^2a^2+d)$. The probability of each core edge equals
$(c\nu_{vj}/T)/(a\nu_{vj})=1/Q$. The additional jobs are uniform on
the remaining edges, with total probability $1-a\mu/Q$.
The value of $Q$ is independent of the sampled neighborhoods.

\subsection{Many roots receive full batches}\label{sec:batch}
For now fix the algorithm's random seed and the two numbers supplied
as its offline optima, extending its behavior arbitrarily on inconsistent
histories. All jobs counted in the window conditions below are core jobs.
We average over the random labeling, the neighborhoods when applicable,
and the $T$ draws. We do not condition on connectivity.

Let $t_j=\lfloor T/2^j\rfloor$ for $1\le j\le h+1$.
A root is successful when, for every $j$, it produces exactly $r$ jobs to
$H_j$ by $t_j$, all in $(t_{j+1},t_j]$. These windows are disjoint.
In particular, by $t_j$ it has no jobs to any $H_i$ with $i<j$ because $t_{i+1}\ge t_j$.

Write $p_j=c\lambda_j/T$ and $\ell_j=t_j-t_{j+1}$. Choose $r$ positions
inside each window. Every other position must avoid the root's streams
whose deadlines have not passed. The forbidden probability at a position
is at most $\sum_j p_j=o(1)$, and its sum over positions is at most
$\sum_j t_jp_j\le w$. Since $1-x\ge e^{-2x}$ for $0\le x\le1/2$ and
$\ell_j p_j\ge r/5$ for large $d$, the probability of success is at least
\[
 e^{-2w}\prod_{j=1}^h\binom{\ell_j}r p_j^r
 \ \ge\ e^{-2w}5^{-w}\ \ge\ 2^{-6w}=:p .
\]
We used $\binom{\ell_j}r\ge(\ell_j/r)^r$. The count $Y$ of successful roots depends only on independent stream
choices. Changing one choice affects at most two roots. Bounded differences
gives $\Prb(Y<sp/2)\le\exp(-\Omega(s^2p^2/T))$, with $s^2p^2/T\ge d^{0.58}$.
For the last inequality, use $s\ge d^{0.7}$, $T\le d^{0.8}$ and
$w\le rh^2\le L_0/1024$.

\paragraph{A deterministic bound on diversions.}
At a given layer $j$, mark a center if at least one of its core jobs
to $H_j$ by $t_j$ is among the first $w-1$ assignments to the receiving
hub. There are at most $m_j(w-1)$ marked centers at this layer, whatever
the final load. Whether a center is marked is determined by the history
through $t_j$ together with the hidden distinction between core and
additional draws.

If $M<w$, every successful root must divert at least one of its $rh$
designated jobs to a hub. Each such diversion marks the root. Therefore,
unless $Y<sp/2$, some layer $j$ has at least $k=\lceil sp/(2h)\rceil$
roots satisfying the following conditions through $t_j$.
\begin{enumerate}
\item Each root has produced no core jobs to any $H_i$ with $i<j$.
\item Each has produced exactly $r$ core jobs to $H_j$.
\item Each is marked at layer $j$.
\end{enumerate}
The three conditions involve only the prefix. We can now drop the
requirement of success in the remaining windows.

\subsection{Exchanging a root and a new center}\label{sec:exchanges}

For $I$ a fixed set of $k$ roots, let $E_{I,j}$ be the event that
all three conditions hold for these roots at layer $j$. We claim
\begin{equation}\label{eq:likelihood}
  \Prb(E_{I,j})\le
   \left(2^{32w}\frac{wm_j}{|D_j|}\right)^k .
\end{equation}
For the probability calculation, attach a tag to each draw specifying
whether it comes from the core or the additional part. These tags are
hidden from the algorithm. In particular an additional job can look
like a core job. Its tag and its public endpoints stay fixed throughout
the exchange.

\paragraph{The cost of exchanging labels.}
For a single root in $I$ exchange its public label with that of any
$v\in D_j$, holding the entire tagged public prefix fixed. Jobs to pools
with index $i>j$ have identical laws under the two roles. Neither role
has a core job to any $H_i$ with $i<j$. Only $H_j$ matters.

For full pools the original likelihood divided by the exchanged likelihood
is $(\lambda_j/\gamma)^{r-y}$, where $y$ counts the new center's core jobs to
$H_j$ in the prefix. This is at most $2^{31w}$.

For uniform graph sampling each center has a random neighbor set in $H_j$,
of size $a\lambda_j$ for an old center and $a\gamma$ for a new one, with
$a\gamma\ge2r$. Conditional on the graph, all support edges have the same probability. A record with
$z$ distinct destinations requires them all in a uniform set of size $g$,
an event of probability $(g)_z/(m_j)_z$, where $(g)_z=g(g-1)\cdots(g-z+1)$.
Averaging over these sets, the likelihood ratio for the root record is
\[
 \frac{(a\lambda_j)_z}{(a\gamma)_z}
 \le(2\lambda_j/\gamma)^r\le2^{32w},\qquad z\le r .
\]
The other record contributes at most one because it moves to a larger
neighborhood. No restriction on repeats is needed. We compare probabilities
of prefixes only, summing over everything that occurs after $t_j$.
In the last inequality we used $j\le h$ and
$\log(2\lambda_j/\gamma)\le 1+31h\le32h$.

\paragraph{Counting the exchanges.}
Choose any injection $f:I\to D_j$ and perform its $k$ disjoint swaps.
For this fixed injection the map on labelings is bijective. The original
mass of any prefix and labeling in $E_{I,j}$ is at most $2^{32wk}$ times the
exchanged mass. The decisions have not changed, so in the exchanged
labeling every member of $f(I)$ is marked at layer $j$.

Now sum over labelings and tagged prefixes and average over the
injections. For each \emph{exchanged} labeling and prefix, the set of
marked centers in $D_j$ has size at most $wm_j$. The fraction of
injections with every image in that set is at most
$(wm_j/|D_j|)^k$, by sampling without replacement. This proves
\eqref{eq:likelihood}. We average over injections after changing
measure, so no conditional uniformity of an injection given a
successful history is needed.

Since $m_j/|D_j|=2^{-42w}$ and $s/k\le2h\,2^{6w}$, a union bound over
$I$ and $j$ costs at most
\[
 h\binom{s}{k}\bigl(w2^{-10w}\bigr)^k
 \le h\bigl(2\mathrm e h w\,2^{-4w}\bigr)^k .
\]
Together with the bound for $Y$, this makes $\Prb(M<w)$ smaller than
$d^{-20}$ for large $d$ since $k\ge d^{0.68}$. This estimate applies for
each fixed report. Indeed $s/k\le2h\,2^{6w}$, $w\to\infty$ and
$k\ge s2^{-6w}/(2h)$.

\paragraph{Revealing the two optima.}
For a multigraph $H$ let $E_H(S)$ count all edge occurrences within $S$.
The density criterion for graph orientations~\cite{Hak65} gives
\begin{equation}\label{eq:hall}
 \OF(H)=\max_{\varnothing\ne S\subseteq[d]}\frac{E_H(S)}{|S|},
 \qquad \OPT(H)=\lceil\OF(H)\rceil.
\end{equation}
Indeed, send one unit of flow to each job, allow it to flow to either
endpoint, and put capacity $x$ at each machine. The cut condition is
$E_H(S)\le x|S|$ for all $S$. Integral capacities admit an integral flow.
Thus the pair of reports has at most $(T+1)d$ possible values. For each
value use a separate run of the algorithm with that fixed advice.
The truthful run agrees with one of them. A union bound, followed by
averaging over the random seed, gives
\begin{equation}\label{eq:advice}
 \Prb(M<w)\le (T+1)d\,d^{-20}\le d^{-10}.
\end{equation}
Conditioning on the truthful report at the outset could destroy the
prefix comparison.

\subsection{The offline cost of the core}\label{sec:residual}

For now omit bridges, the clique and the additional draws used to set the mean. For each new
center $v\in D_j$, assign to $v$ the first $\ell=2r-2$ jobs between $v$ and
$H_j$, or all of them if fewer arrive. This costs at most $\ell$ per center.
Let $\theta=\min(1,\gamma^\ell/\ell!)$ and give each potential edge to $H_j$ weight
$\lambda_j/m_j$ for old centers or $\gamma\sqrt\theta/m_j$ for new ones.
Use $1/a$ for path edges. For the symmetric weight matrix $W$,
\[
 \rho^2=\|W\|_F^2\le 2\sum_{j=1}^h
 \frac{\lambda_j^2+N\gamma^2\theta}{R}+\frac{2d}{a^2}=o(1),
\]
since $\theta\le 2^{-56h(r-1)}$, $\lambda_j\le 2^w$ and
$N\gamma^2\theta\le r^2 2^{-6w-4h}$.

For any simple path or cycle $F$ with prescribed residual multiplicities
$k_e\ge1$, the chance all occur is at most $\prod_{e\in F} W_e a^{1-k_e}$.
Indeed, sum over distinct positions of the required jobs. A full-pool edge
contributes at most $(\nu_{vj}/m_j)^{k_e}$, with $\nu_{vj}/m_j\le1/a$.
In the graph case, inclusion contributes at most $a\nu_{vj}/m_j$ per distinct
edge by sampling without replacement, and its occurrences cost $a^{-k_e}$.
For each new center whose own layer is used, at least $\ell$ additional positions
from that stream were reserved. Summing over their unordered positions
costs at most $\gamma^\ell/\ell!$. This factor covers the $\sqrt\theta$ on each
of at most two incident edges of that layer.

To see the estimate for $\theta$, when $r>1$ use
$\gamma^\ell/\ell!\le(\mathrm e\gamma/\ell)^\ell$ and
$r/\ell\le1$. For $r=1$ we have $\theta=1$. Also
$\log\lambda_j=\log r+j\le r-1+h\le rh$.
These bounds make the sum defining $\rho^2$ tend to zero even
after accounting for all $h$ layers.

\paragraph{One additional unit per machine.}
Delete copies beyond the second, then break each simple cycle, deleting
both copies if necessary. In each remaining tree keep at most one doubled
edge. Give its two copies to opposite endpoints and direct all other edges
away from it. In a tree without a doubled edge direct away from any root.

The expected number of deletions is bounded by
\[
  \frac{T}{6a^2}
  +2\sum_{i\ge3}\rho^i
  +\frac{d}{a^2}\sum_{i\ge2}\rho^i=o(1).
\]
Indeed, triples of equal jobs cost at most $\binom T3/(aT)^2$ since every
core or path edge has probability at most $1/(aT)$. The cycle count is
bounded by $\sum_{i\ge3}\operatorname{tr}(W^i)/(2i)$. Each pair of
doubled edges in a tree gives a path with both ends doubled. The prescribed multiplicity bound above controls
the sum for paths of length $i$ by
$a^{-2}\mathbf1^\top W^i\mathbf1\le d\rho^i/a^2$.
Thus the expected positive excess above $2r-1$ is $o(1)$.
In particular, if $M_{\rm core}$ denotes the best load on the core and
the path together, we have
$\E[(M_{\rm core}-(2r-1))_+]=o(1)$.

\subsection{Calibrating the exact mean}\label{sec:exact-law}

First suppose $2\le b\le L_0/512$.
At $\delta=0$ either offline benchmark has expectation at most
$2r-1+o(1)<b$. At $\delta=8b$ the fixed pair alone has expected count at
least $4b$, forcing mean load at least $2b$ even fractionally. Continuity
for fixed $T$ gives an interior choice of $\delta$ with mean exactly $b$.
The law then has full support. The mean is invariant under center permutations.
The choice of law up to relabeling is therefore independent of the
particular labeling used in the online argument. By~\eqref{eq:advice}
there is a labeling with failure probability at most $d^{-10}$. This
proves part~(i) in this range.

\paragraph{Large target values.}
For $L_0/512<b\le L_0$ we use a separate horizon and law. Take
$T=\lfloor db/4\rfloor$. Every assignment satisfies
$M\ge T/d\ge b/5\ge\sqrt{bL_0}/128$. Under uniform sampling from all
pairs, the probability that any $k$ vertices contain more than $3bk/4$ jobs
is bounded, summing over sizes, by
\[
 \sum_{k=2}^d\left[\frac{\mathrm e d}{k}
       \left(\frac{\mathrm e k}{3d}\right)^{3b/4}\right]^k=o(1/T).
\]
The binomial upper tail used here has mean at most $bk^2/(4d)$.
With $\alpha=3b/4$ the bracket equals
$\mathrm e(\mathrm e/3)^\alpha(k/d)^{\alpha-1}$. For $k\le\sqrt d$
it is $\exp(-\Omega((\ln d)^2))$. For $k>\sqrt d$ it is
$d^{-\Omega(1)}$ and is raised to the power $k$.
By~\eqref{eq:hall}, $\E B\le 3b/4+1+o(1)<b$.
Mix continuously toward a point mass on one pair, where $B\ge T/2$,
to obtain the exact mean at an interior mixture with full support.
This completes the proof of Theorem~\ref{thm:iid}(i).

\subsection{Setting the uniform optimum with a clique}\label{sec:clique}

This step handles every integer $2\le b\le L_0$, including fixed small values.
Only the size of a separate clique changes. The proof chooses an integer size
just below the point where some large vertex set becomes too dense.

\paragraph{A threshold for large sets.}

Put $\varepsilon=10^{-4}$. Vary $n$ from $\lceil\varepsilon ba\rceil$
to $\lceil3ba\rceil$, removing one vertex from the filler path each time
the clique grows. Let $Q_n$ be the full edge count, $T_n=\lfloor Q_n/a\rfloor$
and $X_S$ the number of draws internal to a clique subset $S$. Define
\[
 F_n=\max_{S\subseteq[n],\ |S|\ge\varepsilon n}(X_S-b|S|).
\]
At the lower endpoint, $\E F_n\le\binom n2/a-b\varepsilon n
\le-b\varepsilon n/2<-a^{0.9}$ for large $d$.
At the upper endpoint the whole clique gives
$\E F_n\ge\binom n2/a-1-bn>0$.

The upward jump in this expectation is $O(b)$. Indeed $Q_{n+1}-Q_n=n-1$.
Couple the first $T_n$ draws so that every occurrence of an old clique
edge in the larger graph is retained at the same position in the smaller
graph. This is possible independently at each position because its
probability decreases. For a maximizing set in the larger graph, remove the
new vertex if present, padding by at most one old vertex to meet the size
cutoff. This costs at most $b$ in the penalty. Lost edges cost at most
$n/a$ in expectation for the new vertex, plus $T_{n+1}-T_n=O(b)$ extra draws.

Conditional on any choice of the core graph, the law of all clique
counts is the same, since it depends only on $n,Q_n$ and $T_n$.
Thus we can apply concentration to the independent draws conditional
on the graph, with the same expectation for every graph.

Choose the first $n$ with $\E F_n\ge-a^{0.9}$. It has
$\E F_n=-a^{0.9}+O(b)$. Changing one sample changes $F_n$ by at most one.
Since $T_n\le d^{0.8}$, bounded differences gives
\[
 -2a^{0.9}\le F_n\le0
 \quad\text{except with probability }\exp(-\Omega(d^{0.28})).
\]
In particular, the clique fractional optimum is at least
$b-2a^{0.9}/(\varepsilon n)=b-o(1)$ and large sets satisfy the capacity bound.

\paragraph{Small sets.}

For $2\le k<\varepsilon n$ and $|S|=k$, $\E X_S\le k^2/(2a)\le2bk^2/n$.
The binomial tail and a union bound give
\[
 \Prb(\exists S,\ 2\le |S|<\varepsilon n,\ X_S>b|S|)
 \le\sum_{2\le k<\varepsilon n}
 \left(\frac{4\mathrm e^3 k}{n}\right)^k\frac{2\mathrm e k}{n}=O(n^{-3}).
\]
Indeed each term before simplification is at most
$(\mathrm e n/k)^k(2\mathrm e k/n)^{bk+1}$, and $b\ge2$.
The displayed summands have consecutive ratio at most
$16\mathrm e^4\varepsilon<1/2$.
Outside the two exceptions, the integral optimum of the clique is exactly
$b$ by the density criterion~\eqref{eq:hall}. The exceptional probability times $T_n+b$
is $o(1)$, proving both expected absolute deviation bounds.

\newpage
\subsection{Fixing a single connected graph}\label{sec:fixed-support}

For $b=1$ the probability of no repeated edge is at most
$e^{-T(T-1)/(2Q)}=o(1)$ since $T/a\to\infty$. A repeated pair forces
$\OF\ge1$. For $b\ge2$ use the clique of Appendix~\ref{sec:clique}. Its assignments
are disjoint from those above, $2r-1\le b$, and bridges cost at most $2/a$
in expectation. In both cases the two expected absolute deviations are $o(1)$.

Within each pool any two neighbor sets intersect and all hubs have a
neighbor with probability $1-o(1)$. Indeed the miss probabilities are
bounded by $\exp(-(a\gamma)^2/d)$ and $\exp(-sa\gamma/d)$ respectively.
A union bound suffices and roots connect all pools.

For $b\le L_0/512$, the desired online lower bound follows from
\eqref{eq:advice} and $w\ge\sqrt{bL_0}/128$. For $L_0/512<b\le L_0$ the
uniform construction is unchanged. Here $M\ge\OPT=b$ on the event
of exact optimum, which has probability $1-o(1)$ by integrality and
the expected deviation bound.

Average the sum of the two conditional expected deviations and the
conditional failure probability of the joint event over connected
labeled graphs. The preceding estimates and connectivity with
probability $1-o(1)$ imply that this average is $o(1)$. Some fixed
connected labeled graph attains at most this average. Its draws are
still independent uniform edges. This proves Theorem~\ref{thm:iid}(ii).
\hfill$\square$

\clearpage
\section{Unrelated machines in random order}\label{sec:general}

The \overview{general} assumes processing times at most one.
We prove a bound that adapts to the largest eligible processing time
$P=P(H)$ without knowing it in advance. Write $b=\OPT(H)$ and put
\[
 F(H)=b+\sqrt{b\min\{b,P\}L}.
\]

\begin{theorem}[Unrelated machines in random order]\label{thm:general}
There is an absolute constant $C$ and a deterministic online algorithm
knowing only $d$ such that for any nonempty multiset $H$ of unrelated
jobs in uniformly random order, with arbitrary eligible sets,
\[
 \E[M\mid H]\le C F(H),\qquad
 \Prb\!\left(M>C F(H)\mid H\right)\le(2d)^{-6}.
\]
\end{theorem}

The guarantee scales with the processing times. For $P\le1$ it gives
$O(b+\sqrt{b\log d})$. Corollary~\ref{cor:iid} gives the i.i.d.\ version
and Corollary~\ref{cor:cap} gives the matching ratio for any prescribed
size bound.

As in Section~\ref{sec:unit},
each job compares one virtual copy at each eligible machine.
With unequal processing times, repeatedly choosing a slightly less
loaded copy can be expensive. We first show why a direct weighted
version of the unit rule fails. Our algorithm limits the load at
which it makes this comparison and uses the price framework of
Cheng et al.~\cite{CFPT26} for subsequent fallback assignments.

\paragraph{Why restrict the comparison?}
Consider applying minimum-degree peeling to each prefix and choosing
the copy minimizing $p_{ei}2^{hX_i}$, where $X_i$ is its current load
and $h=\lceil\sqrt L\rceil$. Take $\lfloor d/2\rfloor$ disjoint pairs
$(v,u)$ with $v$ the smaller label in each pair. For large $d$, set
$m=\lfloor(\log d)/4\rfloor$ and $\delta=1/(2m)$. Each pair has
a seed job $(1/2,1)$, $m$ jobs $G=(\delta,1)$ and $m$ jobs
$F=(1,\delta)$, with processing times ordered as $(v,u)$.
Assigning each job to its fastest machine gives loads $1$ and $1/2$.
A makespan below one would force that same assignment, so $\OPT=1$.

Peeling always proposes $v$ because the two endpoints have equal
degree until one is removed. In the local order seed, $G,F,\ldots,G,F$,
the seed puts $1/2$ on the primary copy at $v$. Before each $G$ that
copy leads the alternative copy at $u$ by $1/2$. Since
$\delta 2^{h/2}>1$ for large $d$, the rule sends $G$ to $u$.
The load difference reverses, so $F$ goes to $v$. Thus $v$ receives
load $m+1/2$. The local order has probability
$1/((2m+1)\binom{2m}{m})\ge1/((2m+1)4^m)$ independently across
pairs. With probability $1-o(1)$ some pair therefore incurs load
$\Omega(\log d)$.

We first assume a bound on the processing times and a fractional
offline budget. Appendices~\ref{sec:phase}--\ref{sec:charge} give
an algorithm for a single phase under those assumptions.
Section~\ref{sec:wrapper} removes both assumptions by learning the
two scales online. Section~\ref{sec:implementation} gives explicit
linear programs for the price and list computations.

\subsection{A phase with bounded processing times}\label{sec:phase}
For now the input consists of $n$ jobs with $p_{ei}\le1$. We know a
number $B\ge1$ such that the input admits a fractional assignment $x^*\ge0$
with $\sum_i x^*_{ei}=1$ for every job and
$\sum_e p_{ei}x^*_{ei}\le B$ for every machine. Assignments use eligible
options only. This is a feasibility assumption for the analysis. The
online rule receives neither $x^*$ nor $n$.

\begin{lemma}\label{lem:phase}
Put $h=\lceil\sqrt{L/B}\rceil$, $A=Bh$, and $K=256A$. There is a
deterministic phase algorithm for arbitrary eligible sets whose
maximum load $M_0$ satisfies
\[
 M_0\le 8K+1+dB\quad\text{on every order},\qquad
 \Prb(M_0>8K)\le (2d)^{-12}\quad\text{in uniform order}.
\]
\end{lemma}

Set
\[
 R=2^A,\quad \beta=1+1/A,\quad r=256h^3+1,\qquad
 N=hK,\quad k=hN,\quad \epsilon=B/k=1/(256h^3).
\]
Only the analysis uses $N,k,\epsilon$. Round upper bounds on
cardinalities down to integers when necessary.

\paragraph{The two-copy rule.}\label{sec:algorithm}
Machine $i$ has a primary copy of load $U_i$ and an alternative copy
of load $Z_i$, initially both zero. Each assignment adds its full
processing time to the chosen copy, giving physical load $U_i+Z_i$.
A copy is \emph{open} while its load is below $2K$.

Section~\ref{sec:prices} gives each arrival $e_t$ a primary $\pi_t$
and classifies the job as reserved or unreserved. Unreserved jobs
also have a list $C_t$ containing $\pi_t$. Write $p_t=p_{e_t,\pi_t}$.
Call the proposal small if $p_t\le1/h$ and large otherwise.
Apply the first applicable rule, breaking ties by machine label.

\begin{enumerate}
\item Offer $U_{\pi_t}$ if it is open and $Z_{\pi_t}$ otherwise.
At each other eligible machine $i$, offer $Z_i$. If any offered
copy is open, choose an open offer minimizing $p_{e_t i}2^{hX_i}$,
where $X_i$ is the load of the offered copy at $i$.
\item If no offer is open and either the job is reserved or its
proposal is small, assign it to $U_{\pi_t}$ even though that copy is closed.
\item Otherwise use \emph{fallback}. Choose the alternative copy
$Z_i$ minimizing $p_{e_t i}\exp(Z_i/(64\beta B))$ over $i\in C_t$.
\end{enumerate}

Every fallback has $U_{\pi_t}\ge2K$ and $Z_j\ge2K$ for every
$j\in C_t$, including $\pi_t$. Once $Z_j$ closes, only fallback
assignments can increase it. These facts will let us bound both
the number of relevant jobs and the load they contribute.

As a safeguard, after a machine's physical load first exceeds $8K$,
send every remaining job of the phase to a fastest eligible machine.
The crossing adds at most one and the sum of the minimum processing
times is at most $dB$ by fractional feasibility. This proves the
every-order bound of Lemma~\ref{lem:phase}. To bound the probability
of the first crossing we analyze the process with the safeguard disabled.

\subsection{Prices, primaries, and lists}\label{sec:prices}
A \emph{type} specifies the eligible set and the processing times
within the phase. Write $D_t$ for the unordered prefix through time
$t$, with multiplicities, and $\mathcal T(D_t)$ for its distinct types.
We use two schedules. An integral schedule of an earlier prefix supplies
reservations. A fractional schedule of the current prefix supplies
prices and determines the choices available to unreserved jobs.

\paragraph{Reservations for repeated jobs.}
Partition the positions into consecutive blocks $(a,b]$.
Start with $a=0$, take $b=a+1+\lfloor(a+1)/64\rfloor$, and use $b$
as the next left endpoint. At the start of each block find a
fractional schedule of makespan at most $B$ on $D_a$ and round it
to an integral schedule of makespan at most $B+1$ as described below.
For each type, list the assigned machines of its occurrences in
increasing order, with repetitions. Each entry is a reservation.

On an arrival of that type, consume the next unused entry, if any,
and use its machine as the primary. This job is \emph{reserved}.
The entry is consumed even if the online rule chooses another machine.
If there is no entry left the job is \emph{unreserved}. Discard unused
entries at the end of each block. All schedule and rounding choices
are canonical functions of the unordered prefix, using lexicographic
tie breaking. Temporary indices for copies of a type may be discarded
once its list of reservations has been sorted.

\paragraph{Comparison schedule and potential queries.}
For every unordered prefix $D$, we construct prices $q_i\ge1$ and
fractions $x_{ei}\ge0$, $\sum_i x_{ei}=1$, supported on the minimizers
of $w_{ei}=p_{ei}q_i$ for each $e\in D$. Write $w_e=\min_{i\in S_e}w_{ei}$.
All prices are nondecreasing under insertion and $\sum_iq_i\le 2d$.
The prefix includes all reserved and unreserved occurrences.
For each type $\tau\in\mathcal T(D)$ define a primary $\pi(\tau)$ and
a list $C(\tau)$ from $D$ alone, independently of reservation use.
These are the \emph{potential queries}. An unreserved arrival of type
$\tau$ at $t$ uses this pair for $D=D_t$. With $e$ any representative
of the type, the list must satisfy
\begin{equation}\label{eq:coverage}
 \begin{gathered}
 \pi(\tau)\in C(\tau)\subseteq S_e,\qquad |C(\tau)|\le r+1,\\
 |C(\tau)|<r\ \Longrightarrow\
 \{i\in S_e:w_{ei}<R w_e\}\subseteq C(\tau).
 \end{gathered}
\end{equation}
Write $p_{\tau i}$ for the processing time of type $\tau$ at $i$.
For each machine $i$ we require
\begin{equation}\label{eq:offers}
 \sum_{e\in D}p_{ei}x_{ei}\le4B,\qquad
 \sum_{\substack{\tau\in\mathcal T(D)\\\pi(\tau)=i}}p_{\tau i}\le8B,\qquad
 \sum_{\substack{\tau\in\mathcal T(D)\\i\in C(\tau)}}p_{\tau i}\le8BrR .
\end{equation}
Terms on ineligible machines are zero. The first bound counts
\emph{every occurrence}. The last two count \emph{one representative
per type}. Section~\ref{sec:reverse-types} explains how to use them
under sampling without replacement.

\paragraph{The price LP.}
We adapt the static comparison LP of Cheng et
al.~\cite{CFPT26} to the processing times on the current
prefix. Their ordinary and extra slots correspond to the real and
dummy tokens below. For job $e$ form a collection of tokens. Machine $i\in S_e$ supplies
one real token of cost $w_{ei}$ and $r$ dummy tokens of cost $R w_{ei}$.
Let $g_e(q)$ be the sum of the $r$ least token costs, counting copies.
Use the coordinatewise least maximizer over $q\ge\mathbf1$ of
\begin{equation}\label{eq:prices}
 f_D(q)=\sum_{e\in D}\left(w_e+\frac{g_e(q)}{rR}\right)
               -4B\sum_i(q_i-1).
\end{equation}
The $r$ dummies of a cheapest option show $g_e(q)\le rR w_e$.
Comparison with $x^*$ gives
\[
 f_D(q)\le 2\sum_{e\in D} w_e-4B\sum_i(q_i-1)
 \le 4Bd-2B\sum_i q_i.
\]
Since $f_D(\mathbf1)\ge0$, maximizers exist and satisfy $\sum_i q_i\le2d$.

\paragraph{Monotonicity.}
For a collection of costs, each increasing in just one coordinate,
the sum of the $j$ least costs is supermodular. Indeed, it is
$\int_0^\infty(j-m_q(t))_+\,dt$, where $m_q(t)$ counts the costs
at most $t$. For two vectors $u,v$, the two counts for $u\wedge v$
and $u\vee v$ have the same sum as those for $u,v$, and are respectively
at least the larger and at most the smaller of the latter counts.
Convexity of $(j-x)_+$ proves the assertion. Applying this also to the
minimum over real tokens gives
\[
 f_D(u)+f_D(v)\le f_D(u\wedge v)+f_D(u\vee v).
\]
Thus maximizers are closed under coordinatewise minimum. Compactness
gives a least one. For $D\subseteq D'$, the difference $f_{D'}-f_D$
is increasing. If $u,v$ are the respective least maximizers, then
$f_D(u)+f_{D'}(v)\le f_D(u\wedge v)+f_{D'}(u\vee v)$.
Hence $u\wedge v$ also maximizes $f_D$, proving $u\le v$.

\paragraph{The dual schedule.}
Each summand in~\eqref{eq:prices} is a minimum of linear forms
$a_{e\ell}\cdot q$, indexed by a choice $\ell$ of one eligible machine
and a set of $r$ tokens. The coefficient vector adds the processing
time on the chosen machine and the scaled costs of the selected tokens
per unit price. Introduce a free variable $z_e$ with
$z_e\le a_{e\ell}\cdot q$ for every $\ell$ and write $q=\mathbf1+u$,
$u\ge0$. The dual of the resulting maximization LP is
\[
 \min_{\lambda\ge0}\ \sum_{e,\ell}\lambda_{e\ell}
                   (a_{e\ell}\cdot\mathbf1)
 \quad\text{subject to}\quad
 \sum_\ell\lambda_{e\ell}=1,\qquad
 \sum_{e,\ell}\lambda_{e\ell}a_{e\ell,i}\le4B\quad(i\in[d]).
\]
By strong duality and complementary slackness, an optimal $\lambda$
chooses only minimizing machines and minimizing token sets at the
specified prices. Let $x_{ei}$ be the marginal probability of choosing
machine $i$, and $y_{ei}$ that of selecting its real token. In particular,
\[
 \sum_{e\in D}p_{ei}\left(x_{ei}+\frac{y_{ei}}{rR}\right)\le4B .
\]
All choices of optimal solutions are fixed functions of the unordered
prefix, for example by lexicographic tie breaking and averaging dual
rows for identical records. This averaging preserves all constraints
and optimality. Keep the marginal of each dummy token as well.

\paragraph{Deterministic rounding.}
We adapt the slot rounding of Shmoys and Tardos~\cite{ST93}.
For reservations, round the feasible schedule of $D_a$ with one row
per occurrence. For the potential queries, keep one row per type in
$D_t$ and perform two separate roundings. In the first, each row
selects one machine by rounding the primary marginals $x_{ei}$.
In the second it selects $r$ distinct tokens by rounding the token marginals.

In each rounding, order the items at each machine by decreasing
processing time. An item is a row's option or real token at that
machine, with mass equal to its marginal. Pack these masses consecutively
into unit slots, splitting at slot boundaries. Each dummy token gets
its own private slot and contributes no real-token load.

Use a flow network with row supplies one for machine choices and $r$
for token choices. For each item of marginal $y$, including each dummy,
put a \emph{single} arc from its row to an item node, with lower and
upper bounds $\lfloor y\rfloor$ and $\lceil y\rceil$. From that node
put a unit-capacity arc to every slot intersected in positive length
by the item's packed mass. Each slot sends at most one unit to the
sink. The packing is a feasible fractional flow, so integrality gives
an integral flow. The common incoming arc prevents selecting an item
twice when it straddles two slots. Zero marginals are forbidden and
unit marginals are forced.

At each machine, an item selected from slot $j\ge2$ has processing
time at most the fractional load of the preceding full slot. Each
such slot is charged at most once and the first item costs at most one.
Thus rounding increases the load at each machine by at most one.
This proves the $B+1$ guarantee for the reservations.

\paragraph{List coverage and load.}
Use the rounded primary and list it together with the owners of all
selected real tokens. If the list has fewer than $r$ machines, a
dummy was selected. It has positive marginal and hence belongs to
some minimizing token set. Its cost is at least $R w_e$, while the
$r$ dummies of a cheapest option put the $r$-th cost at most $R w_e$.
Every real token of cost strictly below $R w_e$ therefore belongs to
every minimizing set. Its marginal is one, proving~\eqref{eq:coverage}.
Keeping one representative per type can only decrease the fractional
loads. The rounded primary load is at most $4B+1$, and the list load
is at most $(4B+1)+(4BrR+1)\le8BrR$. This proves~\eqref{eq:offers}.

\paragraph{Optional shortcut for two choices.}
The general rule applies from the first job, regardless of how many
options future jobs have. If the entire input is promised to have at
most two options per job, one may omit reservations, declare all jobs
unreserved, choose a primary maximizing $x_{ei}$, and list exactly the
options with $w_{ei}<Rw_e$. Break ties by label. The primary has mass
at least $1/2$, and every listed token has marginal one since $r>2$.
In this case the last two bounds of~\eqref{eq:offers} hold even when
summed over all occurrences.

\subsection{Reverse exposure with repeated types}\label{sec:reverse-types}

Put $s=\lfloor n/2^h\rfloor$. Call positions $t>s$ late. They meet
at most $47h$ blocks. Indeed, $b+1\ge(65/64)(a+1)$, and the ratio
$(n+1)/(s+1)$ is at most $2^h$. Counting the two boundary blocks gives
at most $2+h\ln 2/\ln(65/64)\le47h$. Thus the total late reserved
work proposed to any machine is at most $47h(B+1)\le94Bh$.

Fix the phase multiset. Exposing the order backwards, the ordered
suffix of job types determines $D_t$. A type of multiplicity $m$ in
$D_t$ is last with probability $m/t$. Thus the distinct-type bounds
in~\eqref{eq:offers} cannot be applied directly to all occurrences.
Moreover, whether a later job used a reservation may reveal information
about the earlier order. We handle both issues by comparing the sum
of interest with an auxiliary sum on all late positions.

\begin{lemma}\label{lem:reverse}
Write $\tau_t$ for the type at time $t$, and let $\mathcal U$ be the
set of late unreserved positions. Read a subset of positions in
decreasing order. At time $t$ let $J$ be the positions already
selected in the suffix. For each possible next type $\tau$, give
selection weight $a_t(\tau,J)$ and skip weight one.

The weights must be defined for \emph{every} hypothetical suffix
subset $J$, using only $D_t$, the ordered suffix of types and $J$.
In particular they may use the potential queries, but may not use
actual reservation statuses or online decisions. Suppose for all
such states that
\[
 0\le a_t(\tau,J)\le\mathrm e-1,\qquad
 \sum_{\tau\in\mathcal T(D_t)}a_t(\tau,J)\le C_0 .
\]
Then, writing $I_{>t}=\{j\in I:j>t\}$, we have
\[
 \E\sum_{I\subseteq\mathcal U}\prod_{t\in I}
       a_t(\tau_t,I_{>t})\le\exp(C_0h).
\]
\end{lemma}

\begin{proof}
In the auxiliary sum allow all late positions to be selected, even
those with reservations. Continue the reverse scan through the entire
block containing $s+1$, allowing only skips at $t\le s$ by setting
$a_t=0$ there. Each partial subset has its own set of registered types,
reset to empty on entering each block in reverse. Write $m_\tau$ for
the multiplicity of $\tau$ in $D_t$ and $z$ for the total multiplicity
of registered types divided by $t$.

Before revealing the next type, multiply the partial weight by
$\exp(-32z)$. Use the following additional factors for the two
extensions, on top of their original weights $1$ and $a_t(\tau,J)$.
\begin{center}
\begin{tabular}{@{}lcc@{}}
\toprule
Type revealed & Skip & Select\\
\midrule
Already registered & $12$ & $12$\\
Unregistered & $1$ & $2^{1-m_\tau}$ and register $\tau$\\
\bottomrule
\end{tabular}
\end{center}
Registration occurs only on the indicated selection branch.

Condition on the ordered suffix of types alone. For each partial
subset the state and accumulated auxiliary weight are determined,
and the next type has probability $m_\tau/t$. Registered types
contribute at most $12\mathrm e z$ before the exponential discount.
Since $m2^{1-m}\le1$ for integers $m\ge1$, the conditional expected
sum of the two extension factors, including their original weights,
is at most
\[
 \exp(-32z)\left(1+(12\mathrm e-1)z+
    \frac1t\sum_{\tau\ {\rm unregistered}}
        m_\tau 2^{1-m_\tau}a_t(\tau,J)\right)
 \le 1+\frac{C_0}{t}\one_{\{t>s\}} .
\]
Here $12\mathrm e-1<32$. Sum over partial subsets and iterate.
Each interval $(\lfloor m/2\rfloor,m]$ contributes at most one to
the harmonic sum, so $h$ successive halvings give
$\sum_{t>s}1/t\le h$. The expected auxiliary sum is at most $\exp(C_0h)$.

It remains to compare the sums on each permutation. Fix a subset
$I\subseteq\mathcal U$. At the first reverse selection of a type in
a block $(a,b]$, let $q$ be its multiplicity at the start of the block
and $\ell$ its number of earlier arrivals in that block. All $q$
reservations have been used, so $\ell\ge q$ and the current multiplicity
$m=1+q+\ell$ satisfies $\ell\ge(m-1)/2$. Each of these $\ell$ earlier
arrivals contributes a factor $12$, even on a skip before the split.
At every earlier step in the block the remaining multiplicity is at
most $m-1$. The discount due to this registration is therefore at least
\[
 \exp\!\left(-32(m-1)\frac{b-a-1}{a+1}\right)
 \ge\exp(-(m-1)/2).
\]
Including the registration factor, the net multiplier is at least
\[
 2^{1-m}12^{(m-1)/2}\exp(-(m-1)/2)
   =(3/\mathrm e)^{(m-1)/2}\ge1.
\]
The discounts factor over registrations by additivity of $z$.
Thus the auxiliary sum includes each genuine subset with at least
its original weight, which proves the claim.
\end{proof}

If we use the optional two-choice rule, all arrivals are unreserved.
The corresponding estimate follows directly when the weight sum
over \emph{occurrences} is at most $C_0$. Conditional on the suffix,
the expected sum of the two extension weights is then at most
$1+C_0/t$ at each late step.

\subsection{Bounding the fallback history}\label{sec:history}

\paragraph{Early loads.}
For the analysis stop the process on first reaching $K/4$ in any copy.
Until then every eligible machine offers an open copy. Put
$\Phi=\sum_i(2^{hU_i}+2^{hZ_i})$. Convexity gives
$2^{hp}-1\le(2^h-1)p$ for $0\le p\le1$. Compare the chosen score
with the offered copy at each eligible machine, using the fixed
feasible schedule $x^*$. On job $e$ this gives
\[
 \Delta\Phi\le (2^h-1)\sum_i x^*_{ei}p_{ei}
                     (2^{hU_i}+2^{hZ_i}).
\]
This bound holds whichever copy each machine offers. After $j<s$
arrivals the next occurrence is uniform among the remaining $n-j$,
so the conditional expected increase is at most
$(2^h-1)B\Phi/(n-j)$. The same bound holds after stopping, when
the increase is zero. Since $(2^h-1)s\le n-s$, iteration gives
$\E\Phi(s)\le2d\exp(B)$. Let $\mathcal E$ be the event that every
copy stays below $K/4$ through time $s$ in the original process.
Then
\[
 \Prb(\mathcal E^c)\le 2d\exp(B)2^{-hK/4}\le2d\exp(-43Bh^2).
\]
On $\mathcal E$ there is no early fallback.

\paragraph{Late proposals.}
Let $\mathcal G$ be the event that for every machine $i$,
\[
 \sum_{t\in\mathcal U}
   \one_{\{\pi_t=i\}}\min\{1,hp_t\}\le N/4 .
\]
Expand the exponential of the sum as a product of $1+(\exp(X)-1)$,
where $X$ is the summand. At each prefix evaluate $X$ for every
type using its potential query. By~\eqref{eq:offers} and
$\exp(X)-1\le2X$, Lemma~\ref{lem:reverse} applies with $C_0=16Bh$.
The moment is at most $\exp(16Bh^2)$, and hence
$\Prb(\mathcal G^c)\le d\exp(-48Bh^2)$. On $\mathcal G$ each machine
has at most $N/4$ large unreserved proposals and at most $K/4$
proposed work from small unreserved jobs at late positions.

\paragraph{The certificate for each fallback.}
On $\mathcal E\cap\mathcal G$, every fallback has a primary $i$ with $U_i\ge2K$.
Subtract all early work on this copy, all late small unreserved work
and all late reserved work. At least
\[
 2K-K/4-K/4-94Bh=290Bh\ge K
\]
units remain from earlier late, large, unreserved jobs assigned to
their primary copy. These positions are disjoint from all fallbacks.
The backward scan uses these positions as a certificate for the fallback.

\paragraph{The backward scan.}
We adapt the scan and subset sum of Cheng et
al.~\cite{CFPT26}. Fix a root $v$ and mark
it with deadline $n$. Scan the late jobs backwards. Keep a fallback
if its receiver is marked and its processing time there exceeds
$\epsilon$. Whenever a job at $t$ is kept, mark each unmarked member
of $C_t$ with deadline $t-1$. Write $J_v$ for the set of kept times.
Call a fallback \emph{tiny} if its size at the receiver is at most
$\epsilon$. The algorithm counts its entire size.

\begin{lemma}\label{lem:scan}
Except on an event of probability at most $d\exp(-94Bh^2)$, whenever
$\mathcal E\cap\mathcal G$ holds, all roots $v$ satisfy $|J_v|\le k$
and the total tiny fallback load on each machine is at most $B$.
\end{lemma}
\begin{proof}
For each root $v$, sum weights over subsets of at most $k$ late,
large, unreserved proposals with at most $h$ distinct primaries.
Start each subset with $I=\varnothing$ and $V=\{v\}$. Read its
positions backwards. At each selected position $t$ multiply by
\begin{equation}\label{eq:weights}
 \begin{cases}
 \exp(-K/2)\min\bigl\{1,\epsilon^{-1}
                \sum_{i\in V\cap C_t}p_{e_t i}\bigr\},
       & \pi_t\notin I,\\
 \exp(p_t)-1, & \pi_t\in I,
 \end{cases}
\end{equation}
then add $\pi_t$ to $I$ and all of $C_t$ to $V$. Denote the sum
of products by $\mathcal W_v$, including one for the empty subset.

To apply Lemma~\ref{lem:reverse}, compute the weights and updates for
every hypothetical subset using only potential queries. Assign zero
weight to selecting a small proposal or exceeding either cardinality
limit. The weights are at most $\mathrm e-1$. Summing over distinct
types, the repeat term is at most $16Bh$ by $|I|\le h$ and
\eqref{eq:offers}. For new primaries, sum over $V$ and use the
list bound in~\eqref{eq:offers}. Since $|V|\le1+(r+1)k$, the total
over both cases is at most
\[
 16Bh+\exp(-K/2)(1+(r+1)k)\,8BrR/\epsilon\le33Bh .
\]
Indeed the factor multiplying $\exp(-K/2)$ is at most
$2^{38}B^2h^{12}2^{Bh}\le\exp(64Bh)$ and $K/2=128Bh$.
Consequently
\begin{equation}\label{eq:W}
 \E\mathcal W_v\le\exp(33Bh^2).
\end{equation}
This bound is unconditional. We now work on $\mathcal E\cap\mathcal G$.

\paragraph{Many distinct primaries.}
If the scan encounters at least $h$ distinct primaries of kept jobs,
select the first kept occurrence of each until $h$ have been selected.
Only these $h$ first occurrences need a marking witness. For each
whose receiver is not the root, also select the position that first
marked that receiver. This position was encountered earlier in the
backward scan. If it was not already selected, its primary already
had a selected first occurrence when the scan reached it. Thus at
most $h$ positions are added, all repeats. By~\eqref{eq:weights}
each repeat has weight at least $1/h$ and needs no further witness.
Each first occurrence has contact factor one after $\exp(-K/2)$.

For each first occurrence append any subset of its certificate of
earlier accepted large unreserved proposals. They are repeats in
reverse order, disjoint from all selected fallbacks, and can only
enlarge $V$. For each primary the sum of the extra products is
$\prod_{t\ {\rm available}}(1+(\exp(p_t)-1))\ge\exp(K)$.
All resulting subsets are distinct and have at most $hN/4\le k$
positions by $\mathcal G$. Thus
\[
 \mathcal W_v\ge h^{-h}\exp(hK/2)\ge\exp(127Bh^2).
\]
With fewer than $h$ distinct primaries we have $|J_v|\le k$ directly.

\paragraph{Tiny work.}
If the tiny fallback load at $v$ exceeds $B$, let $z_i$ be the total
such load from primary $i$ divided by $N\epsilon$. Then $z_i\le1$
and $\sum_i z_i>h$. Choose $h$ distinct primaries and one tiny
representative from each. Their contact factors are at least their
sizes at $v$ divided by $\epsilon$. Append subsets of their certificates
as before. Each representative is the latest selected position of
its primary in forward time, so no subset is counted twice. We get
\[
 \mathcal W_v\ge \exp(hK/2)N^h
       \sum_{|I|=h}\prod_{i\in I}z_i\ge \exp(hK/2).
\]
Indeed after choosing $j$ indices the remaining mass is at least
$h-j$. Summing over ordered choices and dividing by $h!$ proves the
last inequality. Either violation implies
$\mathcal W_v\ge\exp(127Bh^2)$. Apply Markov's inequality to
\eqref{eq:W} and sum over roots.
\end{proof}

\subsection{Bounding the fallback load}\label{sec:charge}

We adapt the charging argument of Cheng et
al.~\cite{CFPT26}. Fix a root $v$ on
$\mathcal E\cap\mathcal G$ and assume the conclusions of
Lemma~\ref{lem:scan}. For each marked machine $i$ let $d_i$ be
its deadline and $\sigma_t$ the receiver of job $e_t$. Define $F_i(t)$
as the non-tiny fallback load at $i$ through time $\min\{t,d_i\}$.
The scan keeps exactly the non-tiny fallbacks at $i$ up to its
deadline. Indeed, the root is marked from the start, every other
machine is first marked at position $d_i+1$, and no fallback is early.
Thus
\[
 F_i(t)=\sum_{\substack{u\in J_v,\ u\le t\\\sigma_u=i}}p_{e_u i},
 \qquad \sum_{i\ {\rm marked}}F_i(n)\le |J_v|\le k .
\]
Only these analytical counters freeze. The actual loads and prefix
prices continue to update.

\paragraph{Decreases in the potential weights.}
The price $q_i(t)$ at prefix $D_t$ is nondecreasing in $t$ by
Section~\ref{sec:prices}. Hence the weight $c_i(t)=q_i(t)^{-1/A}$
is nonincreasing. For marked machines put
\[
 W_i(t)=\exp(F_i(t)/(64\beta B)),\qquad
 T_i(t)=c_i(t)(W_i(t)^\beta-1).
\]
Set $c_i(n+1)=0$ and $\Delta c_i(u)=c_i(u)-c_i(u+1)\ge0$.
Let $\Delta^+$ be the sum of all upward jumps of the $T_i$ at load
updates. Since prices update before loads and each $T_i$ starts
and ends at zero, telescoping gives
\[
 \Delta^+=\sum_{i\ {\rm marked}}\sum_{u=1}^n
     (W_i(u)^\beta-1)\Delta c_i(u).
\]

\paragraph{Comparing actual loads.}
For a kept job $e=e_t$ received by $i$, every $j\in C_t$ had a
closed alternative copy before the assignment and has deadline at
least $t-1$. The closing job overshot the threshold by at most one.
Only fallbacks have increased that copy since then, and tiny ones
contribute at most $B$. Hence
\[
 2K+F_j(t-1)\le Z_j(t-1)\le 2K+1+B+F_j(t-1).
\]
Cancel the common $2K$ in the fallback score comparison and raise
to the power $\beta$. With $\alpha=\exp((1+B)/(64B))\le\exp(1/32)$,
monotonicity of $F_j$ gives, for $j\in C_t$ and $u\ge t-1$,
\[
 \zeta_t^\beta:=(p_{ei}W_i(t-1))^\beta
     \le\alpha(p_{ej}W_j(u))^\beta.
\]
We will bound the charge $D_t^*=p_{ei}c_i(t)W_i(t-1)^\beta$.

\paragraph{Short lists.}
For $|C_t|<r$ put
$V(u)=\max_{j\in S_e}p_{ej}^{-1/A}c_j(u)$.
Let $u_0$ be the first time after $t$ with $V(u_0)\le V(t)/2$,
which exists since $V(n+1)=0$. For $t\le u<u_0$ each maximizer $j$
satisfies $w_{ej}(t)\le w_{ej}(u)<2^Aw_e(t)$. Thus $j\in C_t$
by~\eqref{eq:coverage}. The comparison fractions $x_{ej}(u)$ of
the full prefix $D_u$ are supported on these maximizers. Using
the same fractions to lower-bound $V(u+1)$ gives
\[
 V(u)-V(u+1)\le
 \sum_{j\in C_t}x_{ej}(u)p_{ej}^{-1/A}\Delta c_j(u).
\]
Sum up to $u_0-1$ and extend the nonnegative right hand side through
$n$. Since $D_t^*\le\zeta_t^\beta V(t)$ and $\beta-1/A=1$, we get
\[
 D_t^*\le 2\alpha\sum_{u=t}^n\sum_{j\in C_t}
           p_{ej}x_{ej}(u)W_j(u)^\beta\Delta c_j(u).
\]
Split $W_j(u)^\beta$ into one and its excess over one. The constant
part costs at most $2\alpha r$ per job because
$\sum_{u=t}^n\Delta c_j(u)=c_j(t)\le1$ and $p_{ej}x_{ej}(u)\le1$.
For each $(j,u)$ all charging jobs use the same fractional schedule
of $D_u$, whose load at $j$ counts every occurrence and is at most
$4B$ by~\eqref{eq:offers}. Thus the excess terms together cost at
most $8\alpha B\Delta^+$.

\paragraph{Long lists.}
If $|C_t|\ge r$, the total frozen load is at most $k<rB$, so some
listed machine $j$ has $F_j(n)\le B$. Comparing with this machine
gives $\zeta_t^\beta\le\alpha\exp(1/64)\le\exp(3/64)<2$. Since the
job is non-tiny at $i$, we have
$D_t^*=\zeta_t^\beta p_{ei}^{-1/A}c_i(t)\le2\epsilon^{-1/A}\le2r$.

\paragraph{Phase bound.}
Since $\exp(p_{ei}/(64B))-1\le p_{ei}/(32B)$, the jump on job
$e_t$ is at most $D_t^*/(32B)$. Summing over at most $k$ jumps gives
\[
 \Delta^+\le\frac{2\alpha rk+8\alpha B\Delta^+}{32B},
 \qquad
 \Delta^+\le\frac{2\alpha rk}{(32-8\alpha)B}\le6000h^6 .
\]
Since $Bh^2\ge L$, we have $c_v(n)\ge(2d)^{-1/A}\ge 2^{-h}$.
Now $T_v(n)\le\Delta^+$ gives
$F_v(n)\le64B\ln(1+6000h^6 2^h)\le640Bh$, using $\ln h\le h-1$.
The root has deadline $n$, so this bounds its entire non-tiny
fallback load. Once its primary copy closes, only small unreserved
proposals and reserved jobs can increase it. Consequently
\[
 U_v\le 2K+1+K/4+94Bh,\qquad Z_v\le 2K+1+B+640Bh .
\]
Their sum is at most $1825Bh<8K$. The total failure probability is
at most
\[
 2d\exp(-43Bh^2)+d\exp(-48Bh^2)+d\exp(-94Bh^2)
 \le 4d\exp(-43Bh^2)\le (2d)^{-12}.
\]
On success no machine triggers the safeguard. This proves
Lemma~\ref{lem:phase}.

\subsection{Discovering both scales online}\label{sec:wrapper}
\begin{proof}[Proof of Theorem~\ref{thm:general}]
Write $U=2^{\lfloor\log_2 L\rfloor}$. Assign the first job to a fastest
machine and set $g=S$ equal to its minimum processing time. Maintain
guesses $g$ for the makespan and $S$ for a bound on processing times
within a phase, with $g/S$ a power of two between $1$ and $U$.
Here $U,g,S$ are scalars. Each phase starts with an empty history,
fresh counters and a new sequence of blocks. All schedules and
reservations are reset.

\paragraph{Phase boundaries.}
Before admitting a job $e$ to a phase, test the following conditions
in order, including $e$ in the tests.
\begin{enumerate}
\item Test whether the phase jobs admit a fractional schedule of
makespan at most $g$ using only options of size at most $g$. An empty
eligible set fails the test. On failure assign $e$ to a fastest machine,
let $g'$ be the least $2^j g$ with integer $j\ge1$ and
$2^j g\ge \min_{i\in S_e}p_{ei}$, and set
$(g,S)\gets(g',\max\{S,g'/U\})$.
\item If the first test passes and $S<g$, test whether all options of
$e$ have size at most $S$. On failure assign $e$ to a fastest machine
and set $S\gets2S$.
\end{enumerate}
Either failure ends the phase. Its triggering job belongs to neither
the admitted prefix nor the next phase, which starts with the following
arrival. If both tests pass, retain just the options of size at most
$g$, divide their processing times by $S$, and admit the job to the
algorithm of Lemma~\ref{lem:phase} with $B=g/S$. Define types after filtering
and normalization. All retained times
are at most one, also when $S=g$, and the admitted jobs are fractionally
feasible at $B$. Continue the same admission tests even if the safeguard
of that lemma takes effect.

\paragraph{Order within a phase.}
Condition on the entire labeled history before the phase. The remaining
occurrences are uniformly permuted. Conditional also on the unordered
set of occurrences admitted to this phase, their order is uniform.
Indeed, permuting just these occurrences preserves feasibility at
every earlier prefix by restriction of the final fractional schedule.
It also preserves the size test. The next job, if any, still fails
the same test. Thus every such permutation preserves the phase
boundary. Assignments, reservations and the safeguard have no
effect on either test. We may therefore apply the phase lemma at
this random phase length. Empty phases contribute zero.

\paragraph{Total cost.}
For a phase with parameters $g,S$ put $w=\sqrt{gSL}$. Then $w\ge g$,
and $S Bh=g\lceil\sqrt{L/B}\rceil\le g+w\le2w$.
Every transition at least doubles $gS$. A failed feasibility test
implies $g<b$, since an integral schedule of makespan $b\le g$ would
pass the test. Every job's shortest time is at most $b$, so always
\[
 g\le2b,\qquad S\le g,\qquad S\le\max\{2P,g/U\}.
\]
The last inequality follows by induction because a size failure
requires $S<P$. Include the final parameter pair even if the last
job triggers a transition. Since $U>L/2$, the sum of $w$ over all
phases is bounded on every execution by
\begin{equation}\label{eq:sum}
 \sum_j w_j
 \le (2+\sqrt2)\max_j w_j
 \le (2+\sqrt2)\max\{2\sqrt{b\min\{b,P\}L},\,2\sqrt2\, b\}
 =:D_* .
\end{equation}
The initial job and each triggering job cost at most the $g$ of the
phase they create. Their total cost is at most $D_*$.

Let $M_j$ be the actual makespan contributed by jobs admitted to phase
$j$, with size scale $S_j$ and parameter $K_j=256B_jh_j$. Set
$X_j=(M_j-8S_j K_j)_+$. Conditional on the history up to the phase
start, Lemma~\ref{lem:phase} and the uniform order argument yield
\[
 \E[X_j\mid\text{history}]\le (S_j+d g_j)(2d)^{-12}
 \le (d+1)(2d)^{-12} w_j.
\]
Use zero contributions after termination. Taking expectations, summing
and applying~\eqref{eq:sum} gives
$\E\sum_j X_j\le(d+1)(2d)^{-12}D_*$.
By Markov's inequality $\sum_j X_j\le D_*$ except with probability
at most $(2d)^{-6}$. Finally $8 S_j K_j\le4096 w_j$, so
$M\le4097 D_*+\sum_j X_j$. This proves both conclusions, for example
with $C=40{,}000$.
\end{proof}

\subsection{Computing prices and lists without enumerating token sets}\label{sec:implementation}

The algorithm of Section~\ref{sec:prices} can compute both the prices
and the rounding inputs by linear programs with one variable per
option or token, in addition to job and machine variables. This
avoids a separate constraint for each possible set of $r$ tokens.

\paragraph{Prices.}
Let $\mathcal K_e$ be the tokens of job $e$, and let
$c_{e\tau}(q)$ be the cost of token $\tau$ at prices $q$.
For fixed prices we have
\[
 g_e(q)=\max_{\eta\ge0}
 \left(r\eta-\sum_{\tau\in\mathcal K_e}
                 (\eta-c_{e\tau}(q))_+\right).
\]
Indeed the expression is at most the total cost of any $r$ tokens.
Taking $\eta$ equal to the $r$th smallest cost gives equality, including
when several tokens tie at that cost.

Introduce $\eta_e\ge0$ and one variable $s_{e\tau}\ge0$ per token.
Use the constraints
\[
 s_{e\tau}\ge\eta_e-c_{e\tau}(q),\qquad
 z_e\le p_{ei}q_i\quad(i\in S_e),\qquad q_i\ge1\quad(i\in[d]).
\]
Maximize
\[
 \sum_{e\in D}\left(z_e+
 \frac{r\eta_e-\sum_{\tau\in\mathcal K_e}s_{e\tau}}{rR}\right)
 -4B\sum_i(q_i-1).
\]
For each $q$ the maximum over the other variables equals
$f_D(q)$ in~\eqref{eq:prices}. Fixing the objective at its optimum
and minimizing $\sum_i q_i$ therefore selects the coordinatewise
least maximizing prices, whose existence was proved above.

\paragraph{Rounding inputs.}
Write $c_{e\tau}(q)=a_{e\tau}q_{i(\tau)}$, where $i(\tau)$ is the
machine supplying the token. Use machine marginals $x_{ei}\ge0$ and
token marginals $y_{e\tau}\in[0,1]$, with
$\sum_{i\in S_e}x_{ei}=1$ and $\sum_{\tau\in\mathcal K_e}y_{e\tau}=r$.
For machine $i$ put
\[
 D_i'=\sum_{e:\,i\in S_e}\left(p_{ei}x_{ei}
       +\frac{1}{rR}\sum_{\tau\in\mathcal K_e:\,i(\tau)=i}
                   a_{e\tau}y_{e\tau}\right).
\]
Minimize $\sum_i D_i'$ subject to $D_i'\le4B$ for all $i$.
These are precisely the objective and capacity constraints of the
dual schedule expressed in marginals.

To see that every feasible set of marginals can be used, consider
one job. Its token vector is a convex combination of incidence vectors
of $r$-sets. Indeed, perturb two fractional entries in opposite
directions until one reaches a boundary, in each of the two possible
directions. The original vector is a convex combination of these two
vectors with fewer fractional entries. A single fractional entry is
impossible because the sum is integral. Couple the resulting token
set independently with the machine choice. This recovers a feasible
dual schedule with the same objective value. The deterministic
rounding in Section~\ref{sec:prices} can thus use the marginals directly.

\end{document}